\documentclass[aps,prb,reprint,amsmath,amssymb,superscriptaddress,floatfix,nofootinbib,showkeys]{revtex4-2}

\usepackage{amsmath,amssymb,bm,graphicx,booktabs,microtype}
\usepackage{xcolor}
\definecolor{acsblue}{RGB}{0,102,153}
\usepackage[hidelinks]{hyperref}
\usepackage{placeins}

\hypersetup{
	colorlinks=true,
	linkcolor=red!66!black,
	citecolor=cyan!88!black,
	urlcolor=blue!55!black
}

\allowdisplaybreaks[2]
\newcommand{\B}{\mathcal B}
\newcommand{\W}{\mathcal W}
\newcommand{\e}{\epsilon}
\newcommand{\dd}{\mathrm d}
\usepackage{orcidlink}

\begin{document}

\title{Magnetic confinement, spectral structure, and axial transport of Dirac fermions on helicoidal surfaces}

\author{A. Guvendi\orcidlink{0000-0003-0564-9899}}
\email[]{abdullah.guvendi@erzurum.edu.tr}
\affiliation{Department of Basic Sciences, Erzurum Technical University, 25050 Erzurum, T\"urkiye}

\author{L.M. Nieto\orcidlink{0000-0002-2849-2647}}
\email[]{luismiguel.nieto.calzada@uva.es}
\affiliation{Departamento de F\'{\i}sica Te\'orica, At\'omica y Optica and Laboratory for Disruptive Interdisciplinary Science (LaDIS), Universidad de Valladolid, 47011 Valladolid, Spain}

\author{S. Zare\orcidlink{0000-0003-0748-3386}}
\email[]{soroushzrg@gmail.com}
\affiliation{Helsinki Institute of Physics, University of Helsinki, P.O. Box 64, FI-00014 Helsinki, Finland}

\author{H. Hassanabadi\orcidlink{0000-0001-7487-6898}}
\email[]{hassanhassanabadi@mail.fresnostate.edu  (corresponding author)}
\affiliation{Physics Department, California State University, Fresno, CA 93740, USA}

\date{\today}

\begin{abstract}
We study massless Dirac quasiparticles on an infinite helicoid in a uniform axial magnetic field within a specified intrinsic continuum-surface model. The surface geometry produces a normal magnetic component that reverses sign across the axis and reduces the transverse dynamics exactly to a one-dimensional Dirac operator with reflection-related supersymmetric partners. For every nonzero magnetic coupling and fixed finite canonical longitudinal momentum, the transverse spectrum is discrete, whereas neither formal zero-energy solution is normalizable on the full line. The chiral index consequently vanishes because the effective superpotential has the same sign at both transverse infinities. When its two zeros are well separated, opposite-chirality wave packets form localized kink--antikink-like states, and the lowest positive energy tends to zero as the momentum increases without reaching zero at finite momentum. We distinguish this quasi-zero-mode regime from topological protection, derive a strong-field scaling governed by a confining quartic operator, and calculate the momentum-resolved pseudospin densities and axial group velocities. We also restore graphene length and energy scales and identify the conditions under which the continuum description remains separated from the atomic lattice scale. The handedness symmetry and the bound $|v_g|\leq v_F$ complete the single-particle spectral and transport characterization.
\end{abstract}


\maketitle

\section{Introduction}\label{sec:intro}
Graphene supports low-energy charge carriers described by a two-dimensional Dirac equation, making its spectrum sensitive to electromagnetic fields and to the geometry of the sheet \cite{castroNeto2009}. When the sheet is curved, the continuum description must account for the induced metric and the spin connection \cite{vozmediano2008}. The relation between curvature, strain, and effective gauge fields is more subtle than a direct replacement of flat coordinates by curved ones \cite{deJuan2013}. In particular, a curved-space Dirac model is a continuum assumption whose microscopic validity must be assessed against the underlying lattice description \cite{roberts2022}. We therefore state explicitly the geometric continuum model adopted below and do not claim that it captures all strain-induced hopping corrections.

The helicoid is a useful geometry because it combines nonzero Gaussian curvature with a continuous screw symmetry. Its electronic structure has been studied for both finite nanoribbons and the ideal infinite surface \cite{atanasov2015helicoidal}. The intrinsic massless Dirac equation on an infinite helicoid has also been derived, with the unmagnetized problem found to have no bound states \cite{watanabe}. The present work uses that geometric setting but introduces an external magnetic field directed along the helicoid axis. This field is distinct from strain-generated pseudomagnetic fields, which arise from changes in the hopping amplitudes and carry valley-dependent couplings \cite{zhang2014strain}.

Magnetic confinement of massless Dirac carriers in graphene has been established for spatially varying perpendicular fields \cite{deMartino2007}. Magnetic waveguides can also support snake trajectories and counterpropagating modes near field-reversal regions \cite{oroszlany2008}. Periodic magnetic and pseudomagnetic textures provide another route to boundary modes in graphene \cite{phong2022boundary}. Related transport studies have examined conductance and interaction effects in graphene magnetic waveguides \cite{snake}. Experimental transport along graphene \(p\)-\(n\) interfaces has provided a further setting in which snake-state behavior can be probed \cite{williams2011}. Symmetry properties of snake states have also been analyzed for graphene in sign-changing magnetic fields \cite{liu2015snake}. A recent comparison of electric and magnetic waveguides addresses quantum and classical propagation in planar Dirac materials \cite{barranco2024}. These planar systems motivate the present question, but the field profile considered here is generated geometrically: a uniform ambient field acquires a sign-changing normal projection because the helicoid's local normal reverses across its axis.

The magnetic helicoid has already been considered for finite-width graphene nanoribbons, where numerical effective potentials and local spectral properties were investigated \cite{background}. Further work has addressed twist-dependent Weyl-pair dynamics in magnetized nanoribbons \cite{gurtas2025twist}. Photonic modes in twisted graphene nanoribbons have also been studied within a covariant vector-boson framework \cite{guvendi2025photonic}. These studies establish a broader context for geometry-dependent excitations, while the present paper focuses on the single-particle, massless Dirac spectrum on the infinite helicoid.

The geometric setting also connects to the wider theory of quantum motion in curved guides. A gauge-theoretic formulation of nonadiabatic couplings in curved quantum waveguides has been developed \cite{stockhofe2014}. Effective interactions induced by confinement to curved dimensions have been analyzed in a separate setting \cite{schmelcher2011}. Classical scattering on an inhomogeneous helix has been studied for charged particles \cite{zampetaki2013} and the band structure of Wigner crystals on a closed helix has also been investigated \cite{zampetaki2015a}. Nonlinear excitations of helically confined charges provide another example of geometry-dependent dynamics \cite{zampetaki2015b}. Structural crossovers and sliding transitions have been reported for interacting charges on helices \cite{zampetaki2017}, while the bending response of a charged helix has been considered under electrostatic forcing \cite{zampetaki2018}. External-field-driven dynamics on a closed helix has also been examined \cite{siemens2021}, a recent work has studied equilibrium correlations of long-range interacting particles on a helix \cite{dorre2025} and the quantum two-body problem on a helix and its wave-packet dynamics have likewise been addressed \cite{schmelcher2026}. These works concern different degrees of freedom and physical mechanisms; they are cited here as geometric context rather than as direct precedents for the Dirac problem.

The present analysis starts from the covariant single-particle Hamiltonian and exploits the screw symmetry to reduce it exactly to a one-dimensional Dirac operator at fixed canonical longitudinal momentum. The resulting supersymmetric partner operators are related by spatial reflection. Their behavior at large distances establishes transverse confinement for any nonzero magnetic coupling, while the first-order equations show that none of the formal zero-energy solutions are normalizable over the entire line. The same operator has the formal symmetry structure of Altland--Zirnbauer BDI class, also called the chiral orthogonal class \cite{altlandZirnbauer1997}. Its real-space chiral index nevertheless vanishes because the effective superpotential has equal signs at the two transverse infinities. This distinction is essential: localized low-energy states can occur without a nonzero index or an exact zero mode.

We further characterize the separated localization regions, derive a variational limit in which the lowest positive energy approaches zero at large positive momentum, and obtain a strong-field scaling problem governed by a confining quartic operator. The numerical analysis resolves the dispersion, pseudospin-resolved densities, and axial group velocities. The results describe single-particle bands and do not, without a transport-device model, imply quantized conductance or protection against backscattering.

The remainder of the paper is organized as follows. Section~\ref{sec:geometry} derives the intrinsic geometry and covariant Hamiltonian. Section~\ref{sec:magnetic} introduces the projected magnetic field and establishes the factorization, spectral properties, and chiral index. Section~\ref{sec:regimes} develops the local and strong-field approximations and analyzes the separated localization regions. Section~\ref{sec:numerics} presents the numerical spectra and axial transport. Section~\ref{sec:graphene} restores graphene length and energy scales and assesses continuum validity. Section~\ref{sec:finite} treats finite-width boundary conditions. Section~\ref{sec:outlook} discusses possible extensions, and Section~\ref{sec:conclusion} summarizes the principal results.

\section{Helicoidal geometry and covariant Dirac Hamiltonian}\label{sec:geometry}

We describe the infinite helicoid by an embedding in Cartesian coordinates $(X,Y,Z)$,
\begin{equation}
 \mathbf X(u,v)=(v,u\cos wv,u\sin wv),\quad u,v\in\mathbb R,
 \label{eq:embedding}
\end{equation}
where $w$ is a signed twist density with dimensions of inverse length \cite{helicoid}. Both intrinsic coordinates have dimensions of length. The infinite helicoid has an induced line element given by
\begin{equation}
 \dd s^2=\dd u^2+\chi(u)\dd v^2,\quad \chi(u)=1+w^2u^2.
\end{equation}
The effective spacetime metric is obtained by appending $-v_F^2\dd t^2$, where $v_F$ is the constant Fermi velocity. Writing $a(u)=\sqrt{\chi(u)}$, the nonvanishing spatial Christoffel symbols are $\Gamma^u_{vv}=-aa'$ and $\Gamma^v_{uv}=\Gamma^v_{vu}=a'/a$. The surface is minimal; its mean curvature vanishes, and its Gaussian curvature is \cite{Gibbons}
\begin{equation}
 K=-\frac{a''}{a}=-\frac{w^2}{(1+w^2u^2)^2}.
\end{equation}
The intrinsic Ricci scalar is $R=2K$ \cite{Gibbons}. In particular, let us note that the intrinsic metric and curvature do not distinguish the signs of $w$.

To construct the intrinsic Dirac operator, we use the orthonormal-frame formulation employed in the helicoidal Dirac formulation of Ref.~\cite{watanabe}. Curved-surface Dirac Hamiltonians have also been discussed in the context of topological-insulator surface states \cite{lee2009}. The orthonormal spatial coframe is $e^{\hat1}=\dd u$, $e^{\hat2}=a\dd v$. Its exterior derivative is $\dd e^{\hat2}=(a'/a)e^{\hat1}\wedge e^{\hat2}$. The torsion-free Cartan equation gives $\omega^{\hat1}{}_{\hat2}=-a'\dd v$. In the spatial Pauli representation the corresponding spin connection (with the antisymmetric frame-index pair summed over both orders) is $\Gamma_v=-i a'\sigma^3/2$, with $\Gamma_u=0$. Consequently the intrinsic massless Dirac Hamiltonian, with charge $q$ and an orbital vector potential $\mathcal A$, reads
\begin{equation}
 H=-i\hbar v_F\!\left[\sigma^1\!\left(\!\partial_u+\frac{a'}{2a}-\frac{iq}{\hbar}\mathcal A_u\!\right)
 +\frac{\sigma^2}{a}\!\left(\!\partial_v-\frac{iq}{\hbar}\mathcal A_v\!\right)\!\right].
 \label{eq:ham}
\end{equation}
The term $a'/2a=\chi'/4\chi$ is necessary for symmetry of the transverse derivative with respect to the physical inner product with measure $a\,\dd u\, \dd v$. This is an intrinsic Dirac construction and should not be confused with the extrinsic scalar geometric potential that appears for nonrelativistic particles confined to thin curved layers \cite{ferrari2008schrodinger}. Here the Pauli matrices $\sigma^i$ act on the two-component Dirac pseudospin; they are not the real electron spin. We consider one continuum Dirac species, neglect Zeeman coupling, strain-induced hopping variations, spin--orbit coupling and intervalley scattering. The ambient magnetic field is externally prescribed and the surface is fixed.

\section{Magnetic-field projection and supersymmetric structure}\label{sec:magnetic}

The geometric Dirac operator derived above becomes particularly transparent once the ambient magnetic field is projected onto the helicoidal surface. We first obtain the induced gauge potential and reduce the covariant problem to a flat-measure one-dimensional operator; we then use its factorization to establish the partner spectra, confinement, and zero-mode properties.

\subsection{Projected field and unitary reduction}

We now introduce the external field and determine how its orientation relative to the helicoidal surface produces the effective transverse magnetic profile. The resulting gauge coupling is then incorporated into the Dirac operator before the transverse measure is flattened by a unitary transformation.

\begin{figure*}[htbp]
 \centering
 \includegraphics[width=\textwidth]{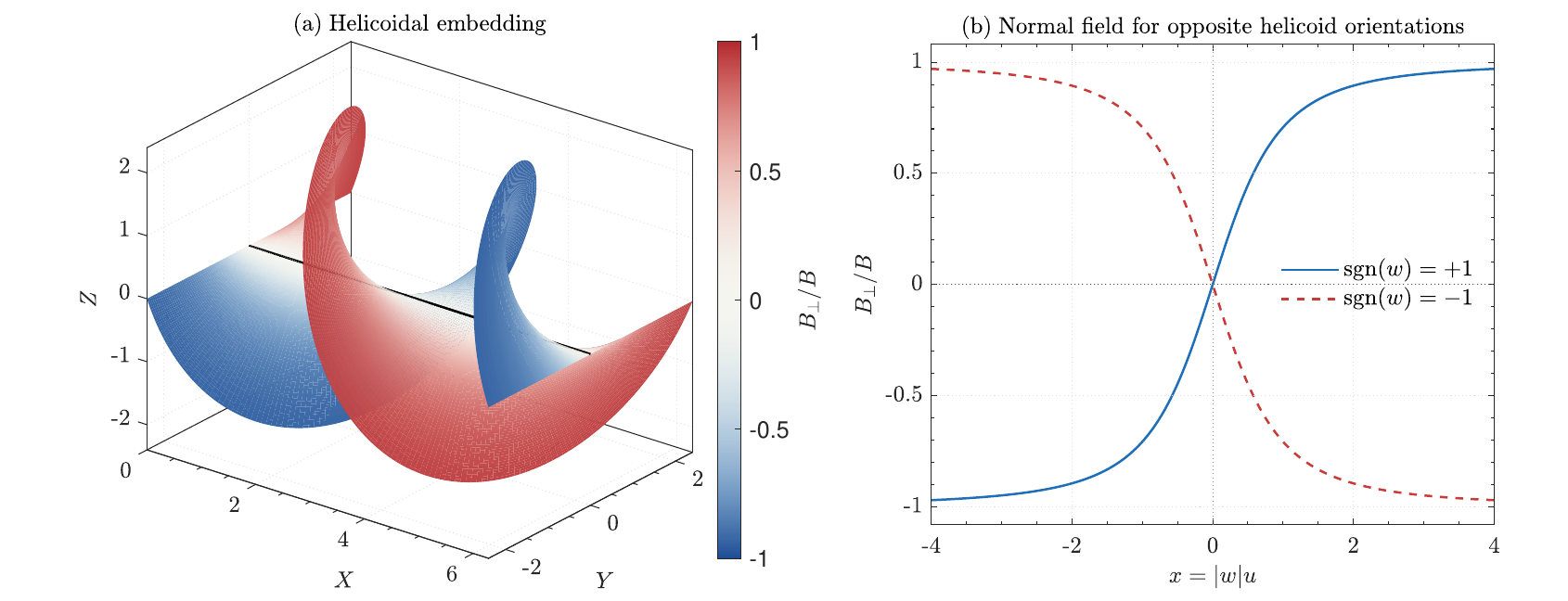}
 \caption{The helicoidal embedding and the orientation-dependent normal magnetic field. (a) Dimensionless helicoid generated from Eq.~\eqref{eq:embedding}, with $X=v$, $Y=x\cos v$, and $Z=x\sin v$, where $x=|w|u$, $v\in[0,2\pi]$, and $x\in[-2.4,2.4]$. The surface color represents $B_\perp/B=x/\sqrt{1+x^2}$ for $\operatorname{sgn}(w)=+1$. (b) The normal field $B_\perp/B=\operatorname{sgn}(w)x/\sqrt{1+x^2}$ for $\operatorname{sgn}(w)=+1$ (solid blue) and $-1$ (dashed red), plotted over $-4\leq x\leq4$. The two curves are related by reversal of the helicoid orientation; both vanish at the axis and approach opposite limits on either side.
 \label{fig:geometry}
 }
\end{figure*}

Let the ambient field be $\boldsymbol{\B}=\B\hat{\mathbf X}$, where $\B$ is signed. A convenient Cartesian gauge is $\mathbf A=\B(0,-Z,Y)/2$. Following the axial magnetic configuration of Ref.~\cite{background}, pulling it back through Eq.~\eqref{eq:embedding} gives \cite{helicoid}
\begin{equation}
 \mathcal A_u=0,\qquad \mathcal A_v=\frac{\B w}{2}u^2.
\end{equation}
With the orientation $\mathbf n=(\partial_u\mathbf X\times\partial_v\mathbf X)/a$, the normal field is
\begin{equation}
 \B_\perp=\frac{\mathcal F_{uv}}{a}=\frac{\B wu}{\sqrt{1+w^2u^2}}.
 \label{eq:normal}
\end{equation}
It vanishes at the axis and approaches opposite constant limits at the two ends of the transverse line; the helicoidal embedding is shown in Fig.~\ref{fig:geometry}(a), and the corresponding normal-field profile is shown in Fig.~\ref{fig:geometry}(b). The signed flux through a symmetric transverse strip per unit $v$ is zero because $\mathcal F_{uv}$ is odd. This cancellation does not imply the absence of orbital confinement.

Screw symmetry allows the use of the stationary ansatz $\Psi=e^{-iEt/\hbar+ik_v v}(F(u),G(u))^T$. The conserved quantity $\hbar k_v$ is a canonical momentum in the specified gauge. Define $\lambda=E/(\hbar v_F)$ and $S=a'/2a$. The magnetic superpotential is
\begin{equation}
 W(u)=\frac{k_v-\beta u^2}{a(u)},\qquad \beta=\frac{q\B w}{2\hbar}.
 \label{eq:W}
\end{equation}
The first-order equations are $\lambda F=-i(\partial_u+S+W)G$ and $\lambda G=-i(\partial_u+S-W)F$. Decoupling, before changing the measure, yields
\begin{equation}
 F''+2SF'+[\lambda^2+S'+S^2-W^2-W']F=0.
 \label{eq:rawF}
\end{equation}
The second component has the opposite sign of $W'$. Here $S'+S^2=(4\chi\chi''-3\chi'^2)/(16\chi^2)$. This connection contribution cancels exactly under the unitary transformation $(F,G)^T=a^{-1/2}\Phi$, which maps the curved transverse inner product to the flat one. In particular, no additional independent scalar curvature potential remains. In the new representation,
\begin{equation}
 \frac{H_{k_v}}{\hbar v_F}=-i\sigma^1\partial_u+\sigma^2W(u).
 \label{eq:unitary}
\end{equation}
We introduce $x=|w|u$, $p=k_v/|w|$, $\eta=\beta/|w|^3$ and $\e=E/(\hbar v_F|w|)$ for $w\ne0$. Absorbing the constant Jacobian into the spinor normalization, the dimensionless operator is
\begin{equation}
 h=-i\sigma^1\partial_x+\sigma^2\W(x),\quad \W(x)=\frac{p-\eta x^2}{\sqrt{1+x^2}}.
 \label{eq:dimensionless}
\end{equation}
The transformed spinor $\varphi=(f,g)^T$ is normalized by $\int\varphi^\dagger\varphi\dd x=1$. For a longitudinal mode normalized per unit axial length, the transverse probability density per unit $u$ is $|w|\varphi^\dagger\varphi$; the corresponding probability density per unit surface area is proportional to $|w|\varphi^\dagger\varphi/a$. In this gauge $\eta=q\B\,\mathrm{sgn}(w)/(2\hbar |w|^2)$. A gauge shift $\mathcal A_v\to\mathcal A_v+C$ must be accompanied by $k_v\to k_v+qC/\hbar$; all results depend on the invariant kinetic combination in Eq.~\eqref{eq:W}. The displayed parameter $p$ fixes the gauge by $\mathcal A_v(0)=0$.

\subsection{Partner spectra and symmetry}

The reduced operator has a natural supersymmetric factorization. This factorization is useful not only for computing the spectrum but also for identifying which properties belong to the complete Dirac spinor rather than to either scalar component equation in isolation.

\begin{figure*}[htb]
 \centering
 \includegraphics[width=\textwidth]{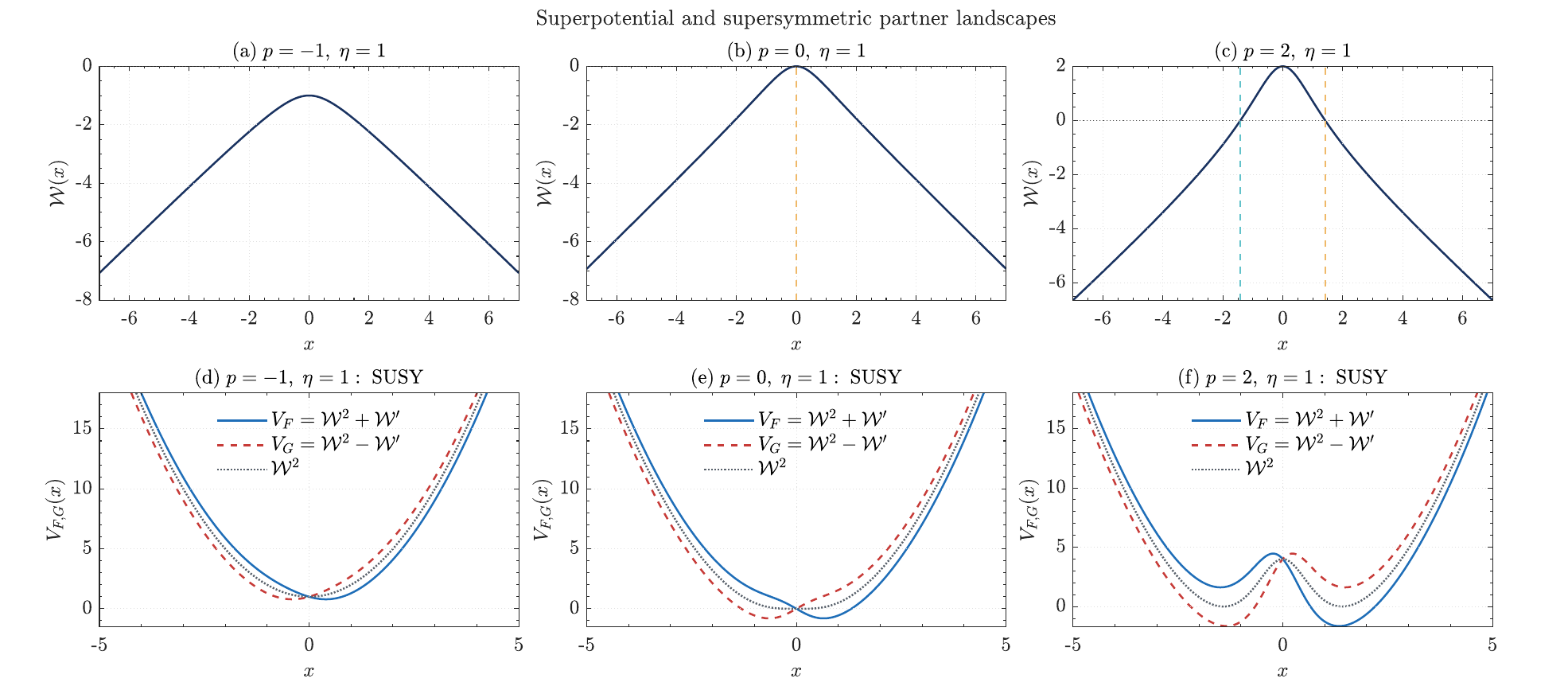}
 \caption{Superpotential and supersymmetric partner landscapes at $\eta=1$. (a)--(c) The superpotential $\mathcal W(x)=[p-x^2]/\sqrt{1+x^2}$ for $p=-1,0,2$, respectively. At $p=-1$ it has no real zero; at $p=0$ it has a double zero at $x=0$ without a sign change; and at $p=2$ it has two simple zeros at $x=\pm\sqrt{2}$. (d)--(f) The corresponding partner potentials $V_F=\mathcal W^2+\mathcal W'$ (solid blue) and $V_G=\mathcal W^2-\mathcal W'$ (dashed red), together with the common term $\mathcal W^2$ (dotted gray). The exact relation $V_G(x)=V_F(-x)$ follows from the evenness of $\mathcal W$. The displayed vertical range is chosen to resolve the wells; it does not truncate the confining asymptotic tails.
 \label{fig:potentials}
 }
\end{figure*}

Let $A=\partial_x+\W$ and $A^\dagger=-\partial_x+\W$ on the full line. The factorization used below is the standard construction of supersymmetric quantum mechanics (SUSYQM) \cite{cooper1995}. A systematic treatment of SUSYQM and its applications to quantum systems is given in Ref.~\cite{junker2019}. Its application to relativistic Dirac Hamiltonians has been developed in detail \cite{junker2020}. The first-order equations become $\e f=-iAg$ and $\e g=iA^\dagger f$. Squaring gives
\begin{equation}
 H_F f=\e^2 f,\quad H_F=AA^\dagger=-\partial_x^2+\W^2+\W',
 \label{eq:partnerF}
\end{equation}
whereas the other component obeys
\begin{equation}
 H_G g=\e^2 g,\quad H_G=A^\dagger A=-\partial_x^2+\W^2-\W'.
 \label{eq:partnerG}
\end{equation}
The derivative entering the potentials is explicitly
\begin{equation}
 \W'=-\frac{x(p+2\eta+\eta x^2)}{(1+x^2)^{3/2}}.
\end{equation}
The correspondence between the relativistic Dirac problem and its scalar partner Hamiltonians \eqref{eq:partnerF}--\eqref{eq:partnerG} is a standard feature of supersymmetric Dirac operators \cite{junker2018}. A broader treatment of supersymmetry for relativistic Hamiltonians is also available \cite{junkerSpin2020}. In the present massless case the grading is $\sigma^3$, and $h^2=\operatorname{diag}(H_F,H_G)$ in the adopted representation. These scalar Hamiltonians are nonnegative by factorization. For each nonzero energy, the second component is reconstructed by $g=iA^\dagger f/\e$, and the two components have equal integrated probability. This is a single Dirac eigenstate, not two independently quantized pseudospin sectors. Moreover, $\W$ is even in $x$, so $V_G(x)=V_F(-x)$ exactly. The reflection relation between the partner potentials has a direct consequence for the spinor densities, which we establish explicitly below. Figures~\ref{fig:potentials}(a)--(c) show the superpotential for the three representative momenta, while Figures~\ref{fig:potentials}(d)--(f) show the corresponding partner potentials; their different shapes do not represent an energy splitting.

For completeness, the component-density relation can be made explicit. Let $f_n$ be a unit-normalized eigenfunction of $H_F$ with eigenvalue $\varepsilon_n^2>0$. The first-order Dirac equation reconstructs the other component as $g_n=iA^\dagger f_n/\varepsilon_n$. Since $V_G(x)=V_F(-x)$, the function $f_n(-x)$ is an eigenfunction of $H_G$ with the same eigenvalue. The one-dimensional bound-state eigenvalues are simple, and the intertwining relation therefore implies that $g_n$ is proportional to $f_n(-x)$. Moreover,
\[
\|g_n\|^2=\frac{1}{\varepsilon_n^2}
\langle f_n,AA^\dagger f_n\rangle=\|f_n\|^2=1.
\]
Thus a normalized Dirac eigenstate may be written, up to the phase fixed by the first-order equation, as
\[
\varphi_n(x)=\frac{1}{\sqrt2}
\begin{pmatrix}f_n(x)\\ e^{i\theta_n}f_n(-x)\end{pmatrix}.
\]
This proves that each component carries one half of the total norm and that the total density is even, whereas the component-density difference is odd. 

The anticommutation $\{h,\sigma^3\}=0$ gives electron--hole pairing. A second identity follows from $\W(x;-p,-\eta)=-\W(x;p,\eta)$ and conjugation by $\sigma^1$:
\begin{equation}
 \e_n(p,\eta)=\e_n(-p,-\eta),
 \label{eq:chirality}
\end{equation}
where $\e_n$ denotes a positive-energy branch. Reversing the helicoid handedness at fixed field or reversing the field at fixed handedness changes the sign of $\eta$ and reflects the dispersion in $p$. At fixed $p$, the two spectra need not coincide. However, the spectrum as a set over all real $p$ cannot distinguish the two signs of $\eta$. The symmetry is a directional relation, not a proof of equilibrium chirality or topological protection.

\subsection{Global confinement and zero modes}

Having established the partner structure, we now determine the spectral character of the full transverse problem. The decisive information comes from the behavior of the superpotential at large $|x|$, while the existence of a zero mode must be tested using the original first-order equations.

For fixed nonzero $\eta$, the full-line asymptotics are
\begin{equation}
 \W=-\eta|x|+\frac{p+\eta/2}{|x|}+O(|x|^{-3}).
\end{equation}
It follows that
\begin{equation}
 V_{F,G}=\eta^2x^2-2\eta p-\eta^2\mp\eta\,\mathrm{sgn}(x)+O(|x|^{-2}).
 \label{eq:asymptotic}
\end{equation}
The two tails differ by a finite offset within each partner potential. As both tend to positive infinity, the full-line scalar operators possess compact resolvent and a discrete spectrum at every fixed $p$. This establishes transverse confinement for any nonzero magnetic coupling, independently of the sign of the quadratic term in a near-axis expansion. The complete surface is nevertheless longitudinally noncompact: the family of discrete transverse eigenvalues forms continuous bands parametrized by $p$. The asymptotic oscillator tails determine localization at infinity and the leading high-excitation counting law $N(z)\sim z/(2|\eta|)$ for squared energy $z$, but do not determine the low-lying global spectrum.

The zero-mode question is determined by the kernels of the first-order SUSYQM operators, rather than by a local harmonic approximation \cite{helicoid}. The corresponding first-order Dirac factorization is also discussed in Ref.~\cite{junker2020}. At $\e=0$ the two spinor components decouple, with formal solutions $f\propto e^{I(x)}$ and $g\propto e^{-I(x)}$, where
\begin{equation}
 I(x)=\left(p+\frac{\eta}{2}\right)\operatorname{arsinh}x
 -\frac{\eta}{2}x\sqrt{1+x^2}.
 \label{eq:integral}
\end{equation}
For $\eta>0$, $I(x)\to+\infty$ as $x\to-\infty$ and $I(x)\to-\infty$ as $x\to+\infty$; the roles are reversed for $\eta<0$. Hence $e^{I(x)}$ and $e^{-I(x)}$ each diverge at one end, and neither is square-integrable. There is therefore no exact zero-energy eigenstate for finite $p$ when $\eta\ne0$. Combined with compact resolvent and nonnegativity, this establishes $\e_n^2>0$ for every fixed finite $p$. The statement is not a uniform lower bound over all momenta, as shown below. The Aharonov--Casher result concerns zero modes in a planar magnetic field with finite total flux \cite{aharonov1979}. Magnetic confinement and zero-mode counting for graphene quantum dots provide a related setting in which the flux and asymptotic field profile are essential \cite{kuru2018}. In the present geometry the normal field reverses sign and the infinite helicoid does not have an absolutely integrable total magnetic flux; the conclusion follows directly from the full-line normalizability test.

\subsection{Chiral index and the domain-wall interpretation}\label{sec:index}

The chiral symmetry identified above allows the reduced Dirac operator to be assigned a one-dimensional symmetry class and an associated real-space index. It is important, however, to distinguish this symmetry classification of a fixed-momentum sector from the physical symmetries of the magnetized graphene sheet. The anticommutation relation $\{h,\sigma^3\}=0$ gives chiral symmetry. Moreover, because $\mathcal W(x)$ is real, complex conjugation $\mathcal C=\mathsf K$ obeys $\mathcal C h\mathcal C^{-1}=-h$, while $\mathcal T=\sigma^3\mathsf K$ obeys $\mathcal T h\mathcal T^{-1}=h$; both antiunitary operations square to $+1$. Thus, at fixed $(p,\eta)$, the reduced one-dimensional operator has the Altland--Zirnbauer BDI symmetry class, conventionally called the chiral orthogonal class \cite{altlandZirnbauer1997}. BDI is a classification label and denotes the symmetry combination in which time-reversal and particle-hole operations both square to $+1$, with chiral symmetry generated by their product. The tenfold-way classification of gapped free-fermion systems uses this symmetry structure to organize possible topological phases \cite{schnyder2008}. A complementary account of the classification and its dimensional hierarchy is given in Ref.~\cite{ryu2010}. A later review provides a broad account of symmetry-based classifications and topological defects \cite{chiu2016}. These antiunitary symmetries belong to the reduced fixed-parameter operator and must not be identified with physical time-reversal invariance of the original magnetized graphene sheet.

In the grading defined by $\Gamma=\sigma^3$, the off-diagonal blocks are proportional to $A=\partial_x+\mathcal W$ and $A^\dagger=-\partial_x+\mathcal W$. For $\eta\ne0$, the corresponding real-space chiral index is
\begin{eqnarray}
 \operatorname{ind}A
 \!\!&=&\!\!\dim(\ker A)-\dim(\ker A^\dagger)
 \nonumber \\
 \!\!&=&\!\! \frac{1}{2}\left[
 \operatorname{sgn}\mathcal W(+\infty)
 -\operatorname{sgn}\mathcal W(-\infty)
 \right].
 \label{eq:chiralindex}
\end{eqnarray}
The Fredholm condition required for this index formula is satisfied because $|\mathcal W(x)|\to\infty$ at both ends. This is a one-dimensional instance of index constructions for Dirac operators with invertible asymptotic fields \cite{callias1978}. The relation between supersymmetric spectral asymmetry and index theory has also been studied in quantum mechanics \cite{hirayama1983}. In fact, the asymptotic behavior in Eq.~\eqref{eq:asymptotic} gives
\begin{equation}
 \operatorname{sgn}\mathcal W(+\infty)
 =\operatorname{sgn}\mathcal W(-\infty)
 =-\operatorname{sgn}\eta,
 \label{eq:indexzero}
\end{equation}
and therefore $\operatorname{ind}A=0$.
The vanishing index indicates the absence of a net unpaired chiral zero mode; by itself, it does not exclude pairs of zero modes. In the present problem, the stronger conclusion follows directly from Eq.~\eqref{eq:integral}: neither $e^{I(x)}$ nor $e^{-I(x)}$ is square-integrable on the full line. Hence, both chiral kernels are individually trivial. The index is a real-space chiral index of the reduced one-dimensional operator and should not be confused with a Bloch winding number of a periodic lattice Hamiltonian, which is not defined by the present continuum reduction. Related index calculations for fermionic zero modes demonstrate the role of asymptotic fields in the Fredholm problem \cite{weinberg1981}.

The two zeros of $\mathcal W$ that occur when $p/\eta>0$ nevertheless admit a useful local domain-wall interpretation. For $p,\eta>0$, the crossing at $x=-b$, with $b=\sqrt{p/\eta}$, is kink-like, whereas the crossing at $x=+b$ is antikink-like. An isolated kink and antikink would support zero-mode envelopes of opposite chiralities. Here, however, the two structures belong to one smooth profile and their tails overlap; the full-line problem consequently has no exact zero mode. This provides the physical basis for the quasi-zero-mode terminology used below. The relativistic domain-wall mechanism underlying this local interpretation was established in an early study of fermion zero modes \cite{jackiwrebbi1976}. A rigorous analysis of separated Dirac domain walls is available for profiles with finite asymptotic plateaus \cite{lu2020domain}. Its quantitative splitting estimates cannot be transferred unchanged because the present superpotential grows as $-|\eta||x|$ rather than approaching finite constants.
For $\eta=0$ the potentials reduce to $p^2/(1+x^2)\mp px/(1+x^2)^{3/2}$. They are integrable at infinity and vanish there; the positive spectrum is continuous, with no positive square-integrable eigenfunctions for these short-range real potentials. Negative squared energies are excluded by factorization, and the formal zero solutions $e^{\pm p\operatorname{arsinh}x}$ cannot decay at both ends. This reproduces the unmagnetized result of Ref.~\cite{watanabe}. At $w=0$ with an axial ambient field the field is tangent to the plane and the pullback vanishes, recovering free planar Dirac propagation; the dimensionless variables defined above are not appropriate for this singular scaling limit.

\section{Analytical regimes and localization}\label{sec:regimes}

The exact full-line results provide the foundation for examining several complementary localization regimes. We distinguish the local near-axis oscillator approximation from the separated-domain-wall limit and from the strong-field scaling around the magnetic-reversal region; these limits describe different parts of parameter space and should not be conflated.

\subsection{Near-axis expansion and local compensation}

We begin with the behavior close to the helicoid axis, where the metric and gauge contributions can be expanded systematically. This expansion yields a useful local oscillator model, but its validity depends on the resulting wavefunction remaining within the small-$|x|$ region.

For $|x|\ll1$ the dimensionless superpotential is
\begin{equation}
 \W=p-\Omega x^2+D x^4+O(x^6),
 \end{equation}
with
\begin{equation}
 \Omega=\eta+\frac{p}{2},\quad  D=\frac{\eta}{2}+\frac{3p}{8}.
\end{equation}
In dimensional variables the quadratic coefficient is $\Omega_{\B}=\beta+k_v w^2/2$. It characterizes a local compensation between the gauge shift and metric stretching, rather than a global confinement criterion. At $\Omega=0$ the quartic coefficient is $D=p/8$ and is generically nonzero. Expanding the partners to quadratic order gives
\begin{equation}
 V_{F,G}\simeq p^2-2p\Omega x^2\mp2\Omega x.
\end{equation}
When $p\Omega<0$, completing the square yields minima at $x_{F,G}=\mp1/(2p)$. The formal local oscillator eigenvalues are
\begin{equation}
 \e_{n,\mathrm{loc}}^2=p^2+\frac{\Omega}{2p}+(2n+1)\sqrt{-2p\Omega}.
 \label{eq:local}
\end{equation}
This expression is only meaningful for nonnegative squared energy and when the sampled wavefunction remains within the expansion region. A necessary practical criterion is that the sum of the displacement $1/(2|p|)$ and the characteristic width $\sqrt{2n+1}(-2p\Omega)^{-1/4}$ be much smaller than unity. The cubic and quartic contributions must also be small compared with the retained terms. In particular, proximity to the compensation line makes the oscillator length large and invalidates the approximation. For $p=0$ the leading terms are quartic and linear, rather than harmonic. We compare Eq.~\eqref{eq:local} directly with numerical results in Sec.~\ref{sec:numerics}.

\subsection{Separated localization regions and low-energy states}

A distinct low-energy regime emerges when the superpotential develops two well-separated zeros. In that case, the two local domain-wall structures provide a natural description of the spatially separated pseudospin components and of the small, but nonzero, lowest energy.

\begin{figure*}[htb]
 \centering
 \includegraphics[width=\textwidth]{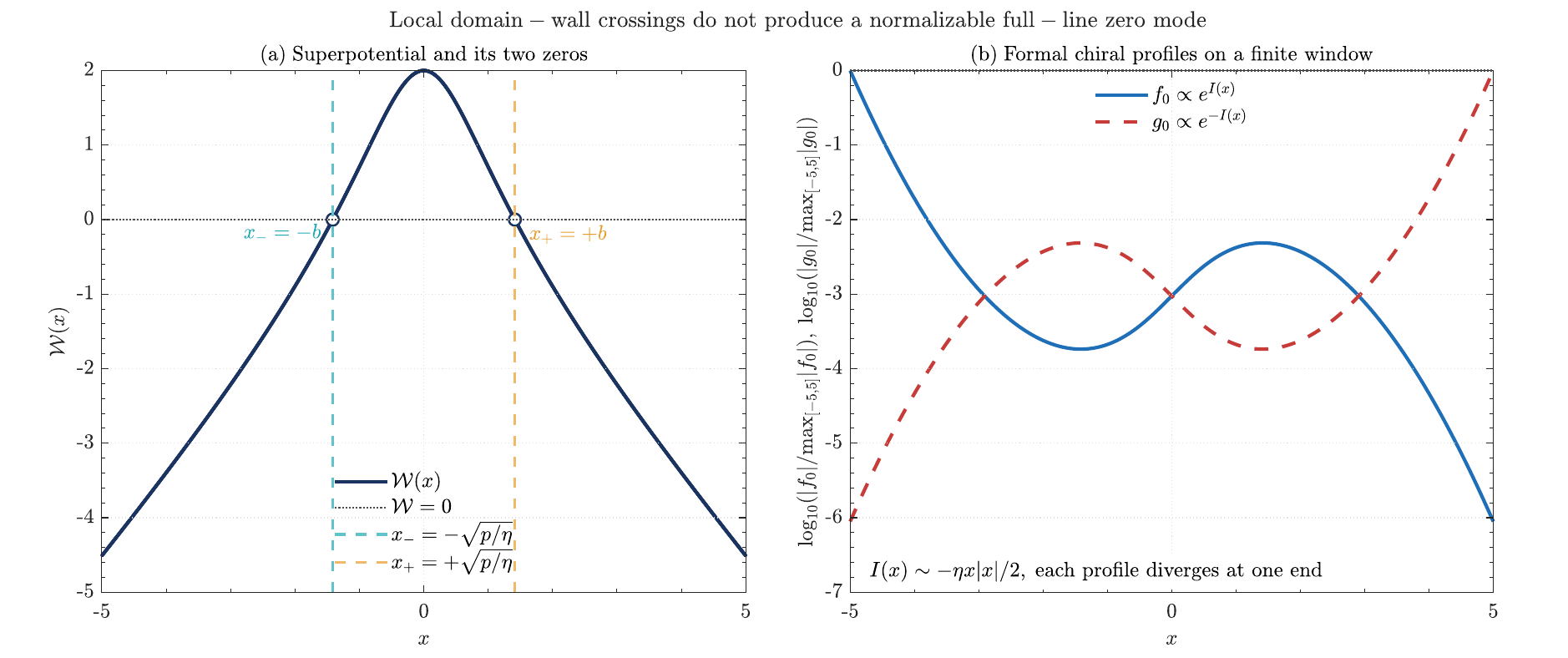}
 \caption{Local domain-wall structure and formal zero-energy profiles for $p=2$ and $\eta=1$. (a) The superpotential $\mathcal W(x)$ has two simple zeros, $x_\pm=\pm b$ with $b=\sqrt{p/\eta}=\sqrt2$; the negative crossing is kink-like and the positive crossing antikink-like. The horizontal dotted line is $\mathcal W=0$, and the colored vertical dashed guides identify the two roots. (b) Logarithms of the formal chiral profiles $f_0\propto e^{I(x)}$ and $g_0\propto e^{-I(x)}$, with each amplitude separately normalized to its maximum on the displayed window $[-5,5]$. These finite-window normalizations are for visualization only and do not imply square integrability on the full line: each formal solution diverges at one spatial infinity, consistently with Eqs.~\eqref{eq:integral} and \eqref{eq:indexzero}.
 \label{fig:domainwall}
 }
\end{figure*}

For $p/\eta>0$, the superpotential has two real zeros $x_\pm=\pm b$ with $b=\sqrt{p/\eta}$. Its slopes at these zeros are
\begin{equation}
 \W'(x_\pm)=\mp\frac{2\eta b}{\sqrt{1+b^2}}.
\end{equation}
For definiteness let $p,\eta>0$. Around $x=b$, $\W\simeq-s(x-b)$ with $s=2\eta b/\sqrt{1+b^2}>0$, and $V_F\simeq s^2(x-b)^2-s$. The partner has the corresponding low-energy well at $-b$. The local oscillator length is $s^{-1/2}$. The two crossings have opposite slopes. Near $x=-b$, $\W\simeq s(x+b)$ and the locally normalizable zero-mode envelope is in the lower component, $g_{\rm loc}\propto\exp[-s(x+b)^2/2]$. Near $x=+b$, $\W\simeq-s(x-b)$ and the corresponding upper-component envelope is $f_{\rm loc}\propto\exp[-s(x-b)^2/2]$. These Gaussian forms are local approximations valid when the wave-packet width $s^{-1/2}$ is small compared with the separation scale and the variation of the slope is negligible over that width. They are not exact global eigenfunctions. The opposite chiralities make the pair susceptible to hybridization; the full first-order problem removes the exact zero eigenvalue. The two crossings are shown in Fig.~\ref{fig:domainwall}(a), while the corresponding formal chiral profiles are shown in Fig.~\ref{fig:domainwall}(b). The local magnetic-field reversal is geometrically generated rather than imposed as a planar field step, so the resulting states should not be identified automatically with the protected snake channels of a planar magnetic interface \cite{liu2015snake}. The right panel is deliberately normalized only on a finite plotting window; it visualizes the opposite local chiral envelopes but does not alter the full-line normalizability conclusion derived from Eq.~\eqref{eq:integral}. The action across the interval between the superpotential zeros is
\begin{equation}
 \mathcal S=\int_{-b}^{b}\W(x)\dd x=(2p+\eta)\operatorname{arsinh}b-\eta b\sqrt{1+b^2}.
 \label{eq:action}
\end{equation}
For $p,\eta>0$, this action equals $I(b)-I(-b)=2I(b)>0$ and quantifies the exponential barrier accumulated between the two local centers. It identifies the parameter controlling their weak overlap, but it is not by itself an eigenvalue formula: a controlled splitting law requires matching the normalized local solutions and their tails, or an equivalent two-state/Schur-complement calculation, including the prefactor and the corrections from the nonconstant slope. We therefore do not assign a numerical tunnelling prefactor or claim an asymptotic equality from Eq.~\eqref{eq:action}.

At fixed $\eta>0$ and $p\to+\infty$, the centers move apart, $b=\sqrt{p/\eta}\to\infty$, while the local slope  $s\to2\eta$. A variational argument establishes the vanishing of the lowest eigenvalue without assuming a semiclassical tunneling prefactor. Choose a fixed smooth cutoff $c(x)$ such that $c(x)=0$ for $x\leq0$, $c(x)=1$ for $x\geq1$, and $c'$ is supported in $[0,1]$. Since $A^\dagger e^{I}=0$, the trial function $\psi_b(x)=c(x)e^{I(x)-I(b)}$ satisfies
\[
\langle\psi_b,H_F\psi_b\rangle
=\|A^\dagger\psi_b\|^2
=\int_0^1 |c'(x)|^2e^{2[I(x)-I(b)]}\,\dd x.
\]
Its norm is
\[
\|\psi_b\|^2
=\int_0^\infty c(x)^2e^{2[I(x)-I(b)]}\,\dd x.
\]
For fixed $\eta>0$, $I$ has a local maximum at $x=b$ and $I(b)-I(1)\to\infty$. The numerator is therefore exponentially suppressed, while the denominator retains a nonzero contribution from a neighborhood of $b$ whose width approaches the finite value $(2\eta)^{-1/2}$. The Rayleigh principle then gives $\varepsilon_0^2(p,\eta)\to0$, and hence $\varepsilon_0(p,\eta)\to0$, even though the zero-mode analysis proves strict positivity at every finite $p$. Higher fixed local excitations approach the oscillator squared energies $4\eta j$ ($j=1,2,\ldots$) in the separated-well limit. Their dimensional energies, $\hbar v_F|w|\sqrt{4\eta j}=v_F\sqrt{2\hbar|qB|j}$, recover the familiar nonzero planar Dirac--Landau energy magnitudes far from the axis. This limiting argument does not amount to extending a large-$|x|$ harmonic approximation across the whole surface.

\subsection{Strong-field scaling near the magnetic reversal}\label{sec:scaling}

An alternative controlled regime follows from the linear reversal of the normal field near the axis. For $\eta>0$, take $\eta\gg1$, $y=\eta^{1/3}x$ and $P=p/\eta^{1/3}$ fixed. The dimensionless Hamiltonian divided by $\eta^{1/3}$ becomes
\begin{equation}
 \frac{h}{\eta^{1/3}}=-i\sigma^1\partial_y+\sigma^2\frac{P-y^2}{\sqrt{1+\eta^{-2/3}y^2}}.
\end{equation}
For fixed $y$ this tends to the Dirac operator with quadratic superpotential $P-y^2$. The corresponding limiting partner spectral problems are
\begin{equation}
 \left[-\partial_y^2+(P-y^2)^2\mp2y\right]\varphi_{F,G}=\mathcal E^2\varphi_{F,G},
 \label{eq:quartic}
\end{equation}
where $\mathcal E=\e/\eta^{1/3}$. They are confining quartic operators and remain reflection related. On bounded $y$ intervals the coefficient corrections are of order $\eta^{-2/3}$. The quartic growth confines the limiting low-lying states, and the numerical convergence below tests that the distant tails of the original helicoidal potential do not generate a competing low-energy well in this scaling regime. We use this as a controlled asymptotic scaling description, rather than claiming a norm-resolvent proof. It is distinct from a near-axis harmonic-oscillator approximation. In dimensional variables its characteristic transverse length and energy are $\ell_*=(2\hbar/|q\B w|)^{1/3}$ and $E_*=\hbar v_F/\ell_*$. The condition $|w|\ell_*\ll1$ identifies the regime in which the local magnetic gradient dominates metric corrections. Negative $\eta$ is obtained by the exact symmetry in Eq.~\eqref{eq:chirality}. The result concerns the intrinsic continuum model; the length $\ell_*$ must still be large compared with microscopic scales for a graphene application.

\section{Numerical spectra and axial transport}\label{sec:numerics}

We now test the analytical conclusions against the full one-dimensional eigenvalue problem and quantify the associated axial band transport. The numerical results are organized around the discretization and convergence checks, followed by the dispersion, component densities, asymptotic scaling, and group velocities.

\subsection{Numerical method and validation}

We solve Eq.~\eqref{eq:partnerF} on a symmetric truncated interval $[-L,L]$ using a centered second-order finite-difference approximation to $-\partial_x^2$ and Dirichlet conditions at the artificial endpoints. These endpoints approximate the decaying full-line eigenfunctions; they are not physical ribbon edges. On the interior grid, the resulting real symmetric tridiagonal matrix has diagonal entries $2/h_x^2+V_F(x_j)$ and off-diagonal entries $-1/h_x^2$. We extract its four lowest eigenvalues and take their nonnegative square roots to obtain the positive Dirac energies. The matrix is real, symmetric, and tridiagonal, so its eigenvalues can be obtained with any standard symmetric tridiagonal eigensolver; the mathematical results do not depend on a particular programming language or software package. The second spinor component is reconstructed using the first-order intertwining relation; its density can equivalently be obtained from the exact reflection symmetry. The dispersion curves plotted in Figures~\ref{fig:dispersion} and \ref{fig:transport} use $L=18$, $h_x=0.01$, and 81 equally spaced momenta over $[-2,2]$ for each of $\eta=0.5,1,2$. 
\begin{table*}[bhtp]
 \centering\small
 \caption{Ground-state dimensionless energies from finite-difference calculations. The columns $(14,0.02)$ and $(22,0.005)$ provide independent box/grid checks. The extrapolated value is obtained from the two fixed-box calculations $(18,0.01)$ and $(18,0.005)$ using Richardson extrapolation of the squared energies. The displayed digits are numerical diagnostics.
 \label{tab:convergence}
 }
  \begin{ruledtabular}
  \begin{tabular}{rrrrrrr} 
 $p$&$\eta$&$(14,0.02)$&$(18,0.01)$&$(18,0.005)$&$(22,0.005)$&Extrapolated\\\midrule
 $-2$&$0.5$&1.878483&1.878485&1.878485&1.878485&1.878485\\
 $0$&$1$&0.663116&0.663133&0.663138&0.663138&0.663139\\
 $2$&$0.5$&0.005957&0.007185&0.007461&0.007461&0.007551\\
 $2$&$1$&0.025573&0.026512&0.026742&0.026742&0.026818\\
 $2$&$2$&0.077867&0.078742&0.078959&0.078959&0.079031\\ 
 \end{tabular}
 \end{ruledtabular}
\end{table*}
Separately, at the selected parameter points reported in Table~\ref{tab:convergence}, we compare $h_x=0.01$ and $0.005$ at fixed $L=18$ and remove the leading discretization error by extrapolating the squared energies according to $\varepsilon^2(h_x)=\varepsilon^2(0)+C h_x^2+O(h_x^4)$. Explicitly,
\[
\varepsilon_{\rm ext}^2=
\frac{4\varepsilon^2(h_x/2)-\varepsilon^2(h_x)}{3}.
\]
The $L=14,h_x=0.02$ and $L=22,h_x=0.005$ calculations in Table~\ref{tab:convergence} are independent box/grid checks, not inputs to that fixed-box extrapolation. The finite-difference prescription, matrix elements, boundary conditions, grid parameters, and extrapolation procedure specified here provide the complete numerical definition of the calculations; no external numerical data or separately supplied program is required to define the reported results. The figure-specific dimensionless parameters, finite computational intervals, grid spacings, and display settings are collected in Table~\ref{tab:figureparameters}. 
\begin{table*}[htbp]
 \centering
 \small
 \caption{Dimensionless parameter values and numerical settings used to generate Figs.~\ref{fig:geometry}--\ref{fig:atlas}. The finite intervals and grid spacings refer to the numerical eigenvalue calculations; they are not physical ribbon widths or lattice constants. The sparse eigensolver tolerance is $2\times10^{-10}$ for the dispersion, density, approximation, and scaling calculations, $5\times10^{-9}$ for Fig.~\ref{fig:maps}, and $2\times10^{-10}$ for Fig.~\ref{fig:atlas}.
 \label{tab:figureparameters}
 }
\begin{tabular}{c p{0.34\textwidth} p{0.55\textwidth}}
 \toprule\toprule
 Figure & Parameter values & Numerical domain and resolution \\
 \midrule
 1 & $|w|=1$ in the dimensionless embedding; $\operatorname{sgn}(w)=\pm1$ in panel (b) & $v\in[0,2\pi]$, $x\in[-2.4,2.4]$ in panel (a); $x\in[-4,4]$ in panel (b). \\
  \midrule
2 & $\eta=1$; $p=-1,0,2$ & $x\in[-7,7]$, $\Delta x=0.01$; partner-potential display range $-1.5\leq V_{F,G}\leq18$. \\
 \midrule
 3 & $p=2$, $\eta=1$ & Plotting window $x\in[-5,5]$, $\Delta x=0.005$; profiles are separately normalized on this window. \\
 \midrule
 4 & $\eta=0.5,1,2$; $p\in[-2,2]$ (81 points); four branches & Dirichlet finite-difference box $[-18,18]$, $\Delta x=0.01$. \\
 \midrule
 5 & $\eta=1$; $p=-1,0,2$ & $x\in[-7,7]$, $\Delta x=0.01$; each component density integrates to $1/2$, and the total density integrates to unity. \\
 \midrule
 6 & $p=-2$; $\eta\in[1.08,14]$ (55 points); two branches & Dirichlet box $[-18,18]$, $\Delta x=0.02$. \\
 \midrule
 7 & $\eta=2,16,128$; $P\in[-2,2]$ (61 points); two branches & Scaled coordinate $y\in[-7,7]$, $\Delta y=0.01$; includes the limiting quartic operator. \\
 \midrule
 8 & $\eta=\pm1$; $p\in[-2,2]$; $n=0,1,2$ & Uses the dispersion grid and finite-difference settings of Fig.~4. \\
 \midrule
 9 & $p\in[-2.5,2.5]$ (61 points); $\eta\in[0.25,2.5]$ (43 points) & Finite-box map on $[-12,12]$, $\Delta x=0.04$. \\
 \midrule
10 & $\eta=1$; $p=-2,-1,0,1,2$ & Finite-difference box $[-9,9]$, $\Delta x=0.025$; logarithmic density floor $10^{-12}$. \\
\bottomrule\bottomrule
 \end{tabular}
\end{table*}
These are numerical choices for the plotted diagnostics, not additional material constants. No numerical values are assigned to $v_F$, $q$, $\B$, or $w$ in the dimensionless plots; a material-specific energy and length scale is restored using $\hbar v_F|w|$ and $|w|^{-1}$, respectively, after the physical parameters are specified.

Table~\ref{tab:convergence} separates the fixed-box grid extrapolation from the independent box-size check. The smallest energies require particular care because their relative discretization errors are appreciably larger than those of the higher states. We therefore extrapolate $\varepsilon^2$, rather than $\varepsilon$, and do not interpret a small positive numerical value as an exact zero mode. The positive extrapolated energies are consistent with the analytic no-zero-mode result. Group velocities are evaluated from the scalar Hellmann--Feynman expression and checked against the derivative of the numerical dispersion.

The convergence values in Table~\ref{tab:convergence} follow from the finite-difference operator and extrapolation prescription specified above. At $\eta=1$, the ground-branch energies at $p=-2$, $0$, and $2$ are $2.17028$, $0.66314$, and $0.02682$, respectively. The ground-state expectation values of the $F$-component coordinate at $p=-1,0,2$ are $0.32599$, $0.55134$ and $1.43653$, in agreement with the reported rounded values. The corresponding ground-branch velocities are $v_g/v_F=-0.81002,-0.62351,-0.06004$ at $p=-2,0,2$; the first excited branch at $p=2$ gives $v_g/v_F=0.21923$. Over the stated 81-point momentum grid and the four lowest branches for $\eta=0.5,1,2$, the largest sampled absolute velocity is $0.84757v_F$. At $p=-2,\eta=12$, the full numerical ground energy is $3.21474$, while Eq.~\eqref{eq:local} gives $2.80771$, a relative difference of $12.7\%$. The agreement confirms the reported values for the stated discretization; the convergence tests, rather than the number of printed digits alone, determine their warranted precision.

\subsection{Dispersion and spatial pseudospin separation}

With the numerical procedure established, we first examine the positive-energy bands and then resolve the corresponding spinor components in the transverse direction. This order makes it possible to connect the momentum dependence of the spectrum directly to the spatial redistribution of pseudospin.

\begin{figure*}[htb]
 \centering
 \includegraphics[width=\textwidth]{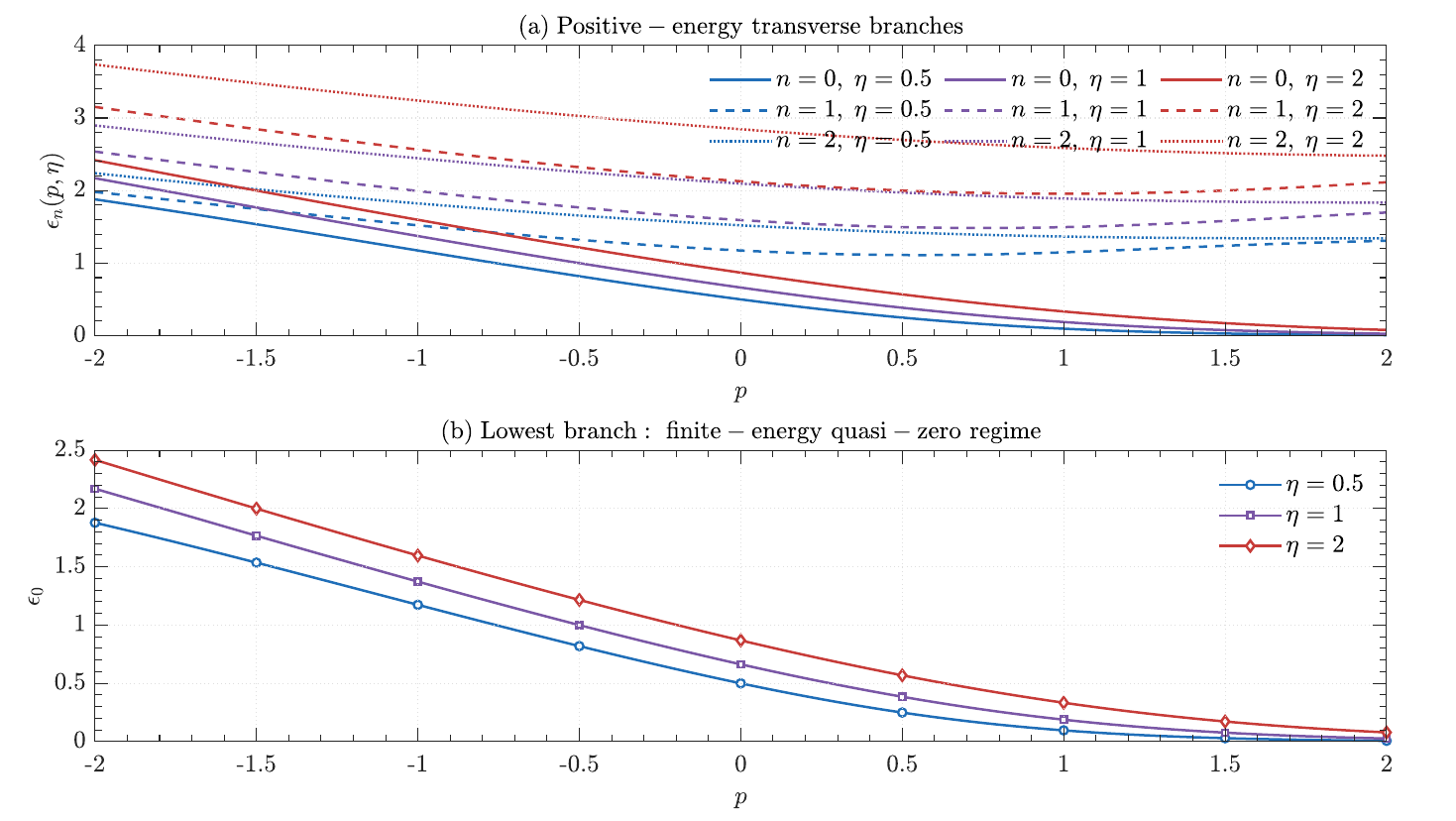}
 \caption{Positive transverse-energy branches obtained from the finite-difference realization of $H_F$ in Eq.~\eqref{eq:partnerF}. (a) The four lowest positive branches $\epsilon_n(p,\eta)$, $n=0,1,2,3$, for $\eta=0.5,1,2$ over $-2\leq p\leq2$. (b) Semilogarithmic representation of the lowest branch, which resolves its strong suppression at positive momentum and shows the finite-energy quasi-zero regime. The calculation uses the symmetric interval $[-18,18]$ and grid spacing $\Delta x=0.01$; the endpoints are numerical Dirichlet boundaries, not physical ribbon edges. Each curve is a Dirac energy branch, not a separate spectrum assigned to one pseudospin component. Negative-energy partners follow from $\{h,\sigma^3\}=0$.
 \label{fig:dispersion}
 }
\end{figure*}

Fig.~\ref{fig:dispersion}(a) displays the first four positive-energy branches, and Fig.~\ref{fig:dispersion}(b) resolves the lowest branch on a logarithmic energy scale. Negative-energy branches follow from the exact anticommutation symmetry. The marked asymmetry in $p$ at positive $\eta$ is the central feature: the lowest branch decreases substantially as $p$ increases, whereas the excited branches can exhibit minima and positive slopes at sufficiently positive momentum. The energy at the same $p$ is not necessarily monotonic in the magnetic coupling. The reflected dispersions for $-\eta$ follow exactly from Eq.~\eqref{eq:chirality}.
For example, at $\eta=1$ the lowest energy falls from approximately $2.1703$ at $p=-2$ to $0.6631$ at $p=0$ and $0.02682$ at $p=2$. This reduction is associated with the separated localization centers described in Sec.~\ref{sec:regimes}, not with a change from a continuous to a discrete transverse spectrum. All three fixed-momentum problems are already confining.

\begin{figure*}[htb]
 \centering
 \includegraphics[width=\textwidth]{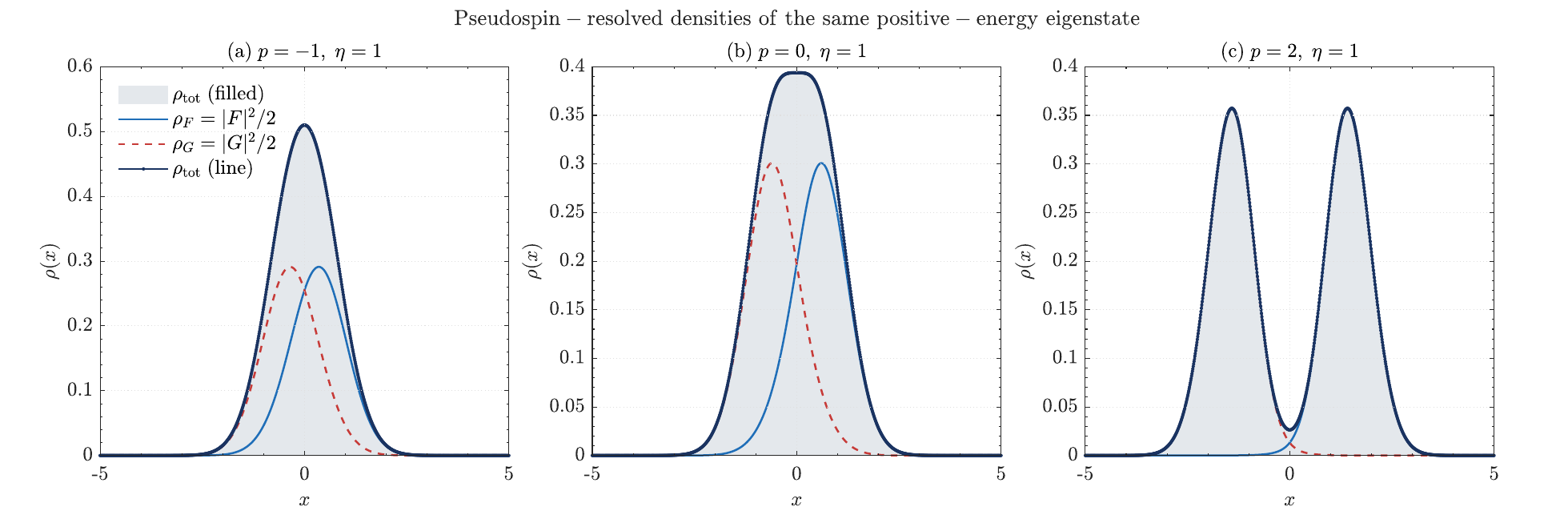}
 \caption{Pseudospin-resolved transverse densities of the same normalized positive-energy ground state at $\eta=1$. Panels (a)--(c) correspond to $p=-1,0,2$, respectively. The solid blue and dashed red curves are $\rho_F=|F_0(x)|^2/2$ and $\rho_G=|G_0(x)|^2/2$; the navy curve and pale filled area show $\rho_{\rm tot}=\rho_F+\rho_G$. The component densities are related by reflection, $\rho_G(x)=\rho_F(-x)$, and each integrates to $1/2$, whereas the total integrates to unity. The profiles are transverse marginal probability densities, not a local density of states. The eigenproblem is evaluated on $[-7,7]$ with $\Delta x=0.01$.
 \label{fig:densities}
 }
\end{figure*}

Figures~\ref{fig:densities}(a)--(c) present the ground-state densities of the two components and their sum for $p=-1,0,2$, respectively. For $p=-1$ they overlap near the axis. At $p=0$ the separation is more pronounced, even though the superpotential has only a double zero at the axis. At $p=2$ the two peaks lie near the distinct superpotential zeros, $x=\pm\sqrt2$. The expectation value of $x$ for the individually normalized $F$ component increases from approximately $0.326$ at $p=-1$ to $0.551$ at $p=0$ and $1.437$ at $p=2$. The $G$ component has the opposite expectation value. Their total integrated pseudospin imbalance vanishes, whereas the component separation is finite. Thus geometry and magnetic coupling control the transverse pseudospin distribution without lifting the partner isospectrality.

\subsection{Comparison with analytical regimes}

The numerical spectrum also provides a direct way to assess the range of validity of the two analytical limits. We first compare the near-axis oscillator estimate with the full operator and then examine convergence toward the strong-field quartic problem.

\begin{figure*}[htb]
 \centering
 \includegraphics[width=\textwidth]{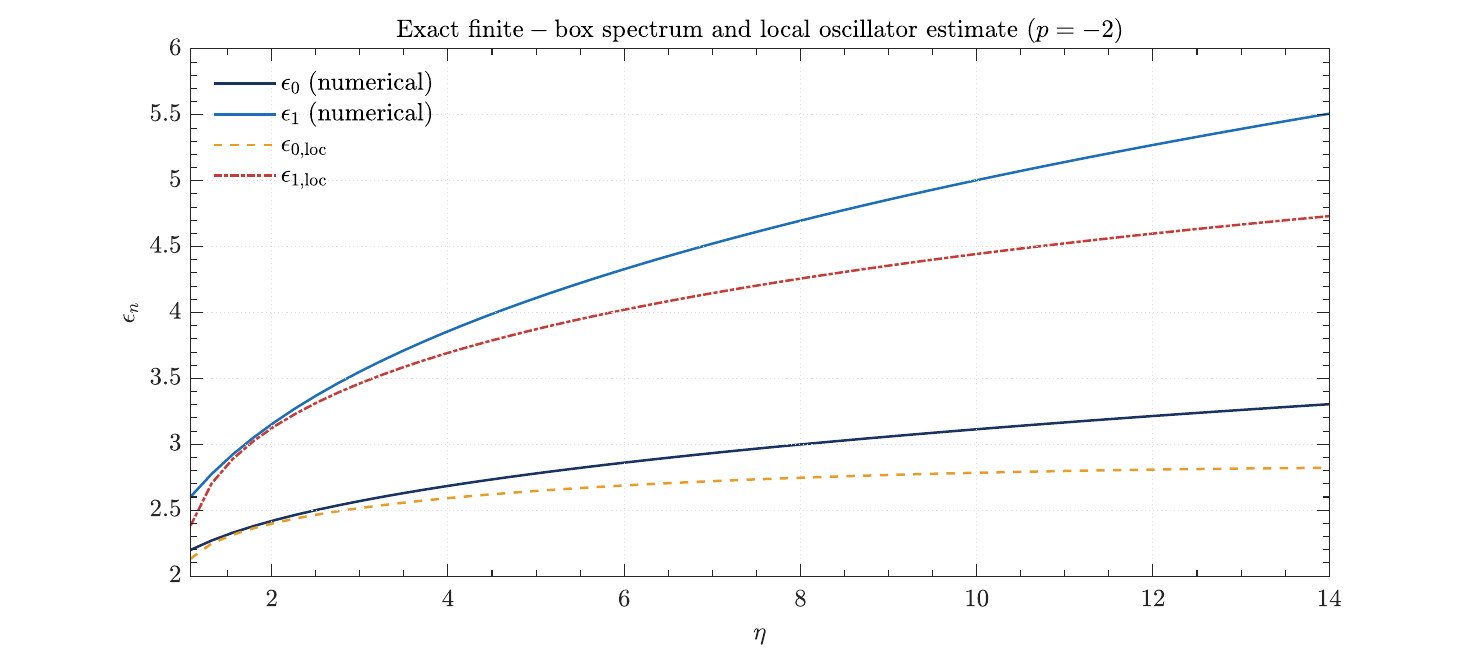}
 \caption{Test of the near-axis oscillator approximation in Eq.~\eqref{eq:local} at fixed $p=-2$. The solid curves are the two lowest positive eigenenergies of the full partner operator $H_F$; the dashed and dash-dotted curves are the corresponding local estimates $\epsilon_{0,\mathrm{loc}}$ and $\epsilon_{1,\mathrm{loc}}$. The parameter is varied over $1.08\leq\eta\leq14$, where $p\Omega<0$ with $\Omega=\eta+p/2$. The full numerical calculation uses $[-18,18]$ and $\Delta x=0.02$. The comparison demonstrates the restricted validity of the local expansion; the approximate curves are not global quantization formulas.
 \label{fig:approx}
 }
\end{figure*}

\begin{figure*}[htb]
 \centering
 \includegraphics[width=\textwidth]{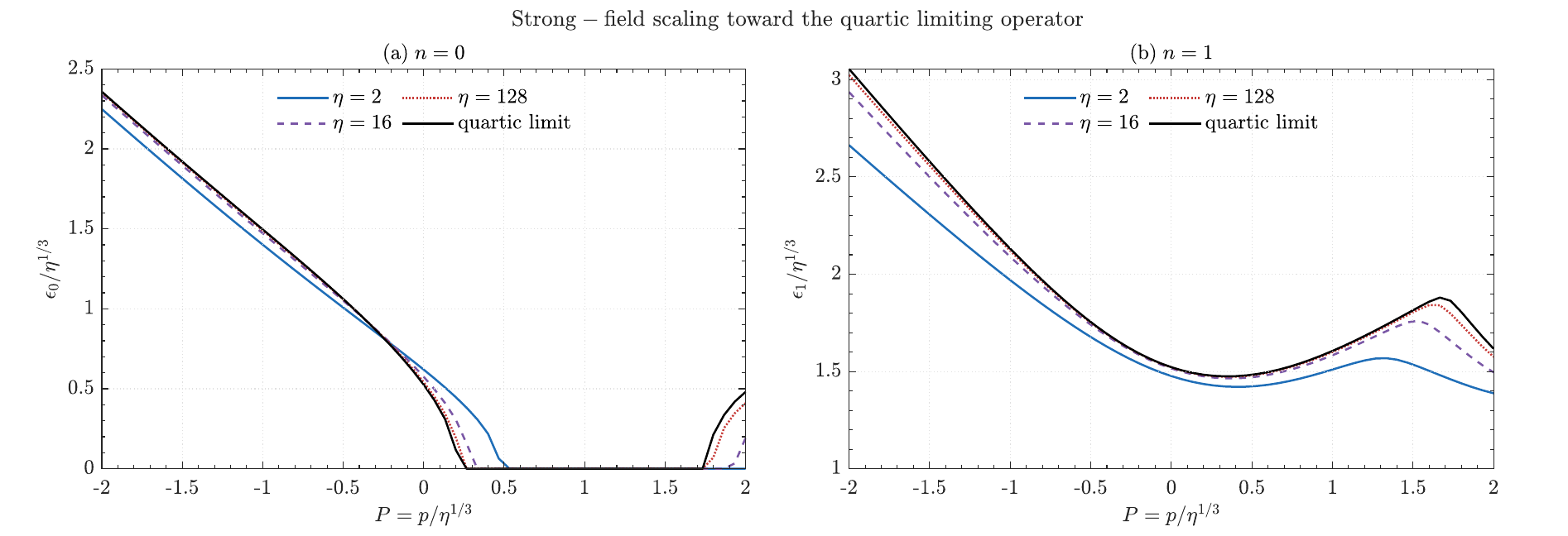}
 \caption{Strong-field scaling toward the quartic limiting operator in Eq.~\eqref{eq:quartic}. (a) Lowest scaled branch $\epsilon_0/\eta^{1/3}$ and (b) first excited scaled branch $\epsilon_1/\eta^{1/3}$ as functions of $P=p/\eta^{1/3}$. Colored curves show the full helicoidal problem for $\eta=2,16,128$; the black curve is the corresponding eigenvalue of the limiting partner operator $-\partial_y^2+(P-y^2)^2-2y$. The scaled momentum is sampled over $-2\leq P\leq2$. The convergence of both branches toward the quartic result tests the strong-field reduction independently of the local harmonic approximation.
 \label{fig:scaling}
 }
\end{figure*}

Fig.~\ref{fig:approx} compares the two lowest full-operator branches with their local oscillator estimates at $p=-2$. The positive quadratic coefficient alone is not sufficient to guarantee accuracy. Close to $\eta=1$, the local oscillator width diverges and the approximate spectrum collapses toward $|p|$. At stronger coupling the omitted quartic and cubic terms affect the result as well. For instance, at $\eta=12$ the full numerical ground-state energy is $3.215$, compared with $2.808$ from the local formula, a discrepancy of about $13\%$. This comparison demonstrates why the local oscillator energies should not be interpreted as a global spectral solution. The numerical curves for the full operator remain well defined throughout the parameter interval.
A more systematic description of strong magnetic coupling is provided by Eq.~\eqref{eq:quartic}. In Fig.~\ref{fig:scaling}, energies and momenta are rescaled by $\eta^{1/3}$. The curves approach the two lowest quartic-operator branches as $\eta$ increases from $2$ to $128$. At $P=0$, the scaled ground-state energies are $0.68929$, $0.73204$ and $0.74505$ for $\eta=2,16,128$, respectively, compared with $0.74976$ for the limiting quartic operator. The first excited scaled energies are $1.68876$, $1.85463$ and $1.90702$, approaching the quartic value $1.92592$. This two-branch convergence provides a more discriminating numerical check of the scaling than the ground branch alone. The collapse identifies the magnetic-gradient scale and retains the nonharmonic potential around the field reversal; it is an independent test of the analytical scaling, not a fit to the local oscillator formula.

\subsection{Axial group velocity and handedness reversal}

The band energies determine the propagation of wave packets along the helicoid axis. We obtain the group velocity from the Hellmann--Feynman theorem, which also provides an exact upper bound set by the Fermi velocity.
The longitudinal coordinate $v$ coincides with the Cartesian axial coordinate, although the physical tangent length along a helix is $a\dd v$. The axial velocity of a wave packet built from branch $n$ is therefore
\begin{equation}
 v_g^{(n)}=\frac{1}{\hbar}\frac{\partial E_n}{\partial k_v}=v_F\frac{\partial\e_n}{\partial p}.
\end{equation}
Applying the Hellmann--Feynman theorem \cite{Sakurai} to Eq.~\eqref{eq:dimensionless} gives
\begin{equation}
 \frac{v_g^{(n)}}{v_F}=\int_{-\infty}^{\infty}\frac{\varphi_n^\dagger\sigma^2\varphi_n}{\sqrt{1+x^2}}\dd x.
 \label{eq:velocity}
\end{equation}
The factor $1/\sqrt{1+x^2}$ is the projection of the local longitudinal velocity onto the helicoidal axis. This geometric projection is absent from the usual flat-sheet magnetic-waveguide expression \cite{hausler2008}. Since the operator norm of $\sigma^2$ is unity and $\varphi_n$ is normalized, the exact bound is $|v_g^{(n)}|\leq v_F$. In terms of the unit-normalized scalar eigenfunction of $H_F$, an equivalent formula convenient for computation is
\begin{equation}
 \frac{v_g^{(n)}}{v_F}=\frac{1}{2\e_n}\int |f_n|^2\left[\frac{2\W}{\sqrt{1+x^2}}-\frac{x}{(1+x^2)^{3/2}}\right]\dd x.
 \label{eq:scalar_velocity}
\end{equation}
Here the derivative of the partner potential includes the derivative of $\W'$ as well as that of $\W^2$. The expression is valid for nonzero eigenvalues. The numerical velocities for the displayed bands obey the exact bound. On the stated sampling grid, the largest absolute value among the four lowest branches is $0.84757v_F$ (at $\eta=2$, $p=-2$, on the ground branch).

\begin{figure*}[htb]
 \centering
 \includegraphics[width=\textwidth]{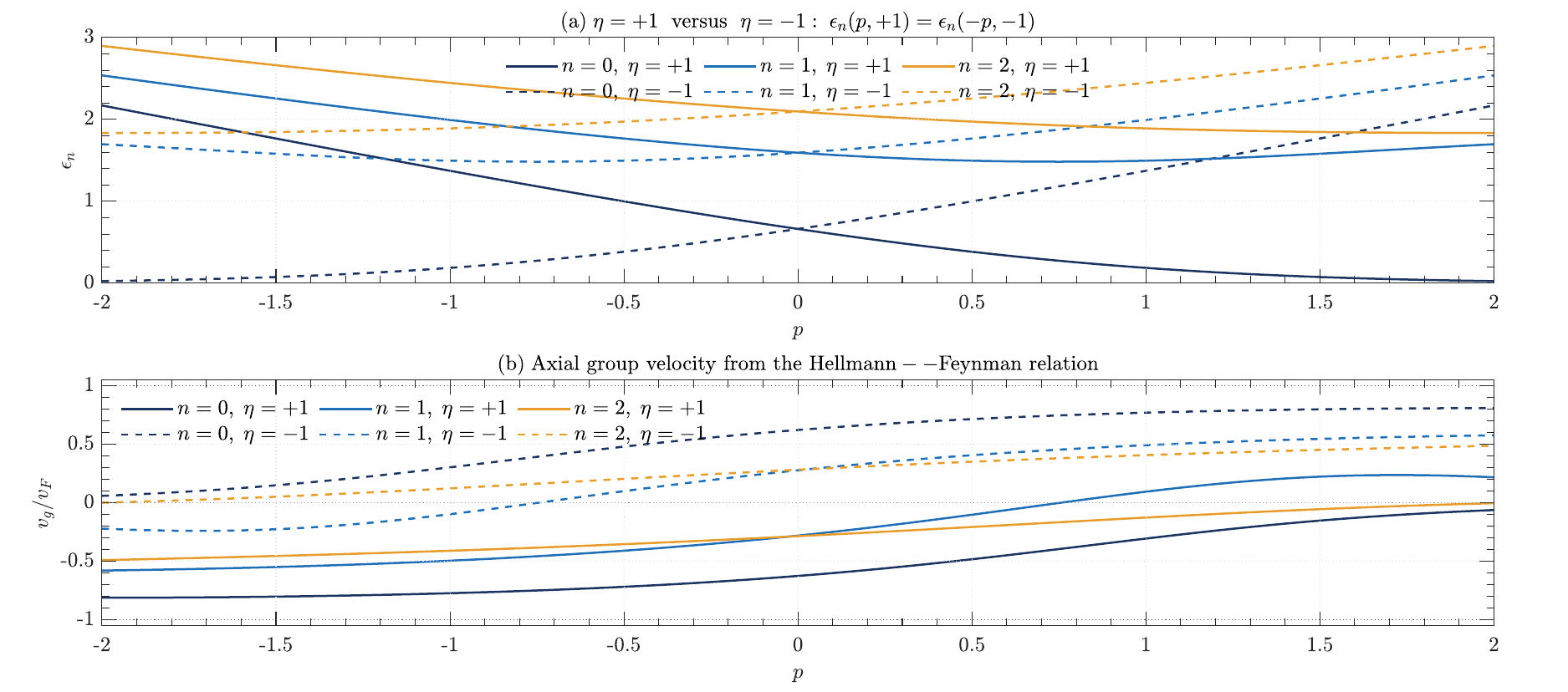}
 \caption{Handedness dependence of the dispersion and axial group velocity for the first three positive branches. (a) Solid curves show $\epsilon_n(p,+1)$ and dashed curves show $\epsilon_n(p,-1)$, for $n=0,1,2$. They obey the exact reflection relation $\epsilon_n(p,+1)=\epsilon_n(-p,-1)$ in Eq.~\eqref{eq:chirality}. (b) The corresponding normalized group velocities $v_g/v_F$, calculated from the Hellmann--Feynman relation in Eqs.~\eqref{eq:velocity} and \eqref{eq:scalar_velocity}; the dotted horizontal lines mark $v_g/v_F=0,\pm1$. The velocity curves satisfy the exact bound $|v_g|\leq v_F$. The momentum interval is $[-2,2]$ and the data are taken from the $\eta=1$ dispersion calculation.
 \label{fig:transport}
 }
\end{figure*}

\begin{figure*}[htb]
 \centering
 \includegraphics[width=\textwidth]{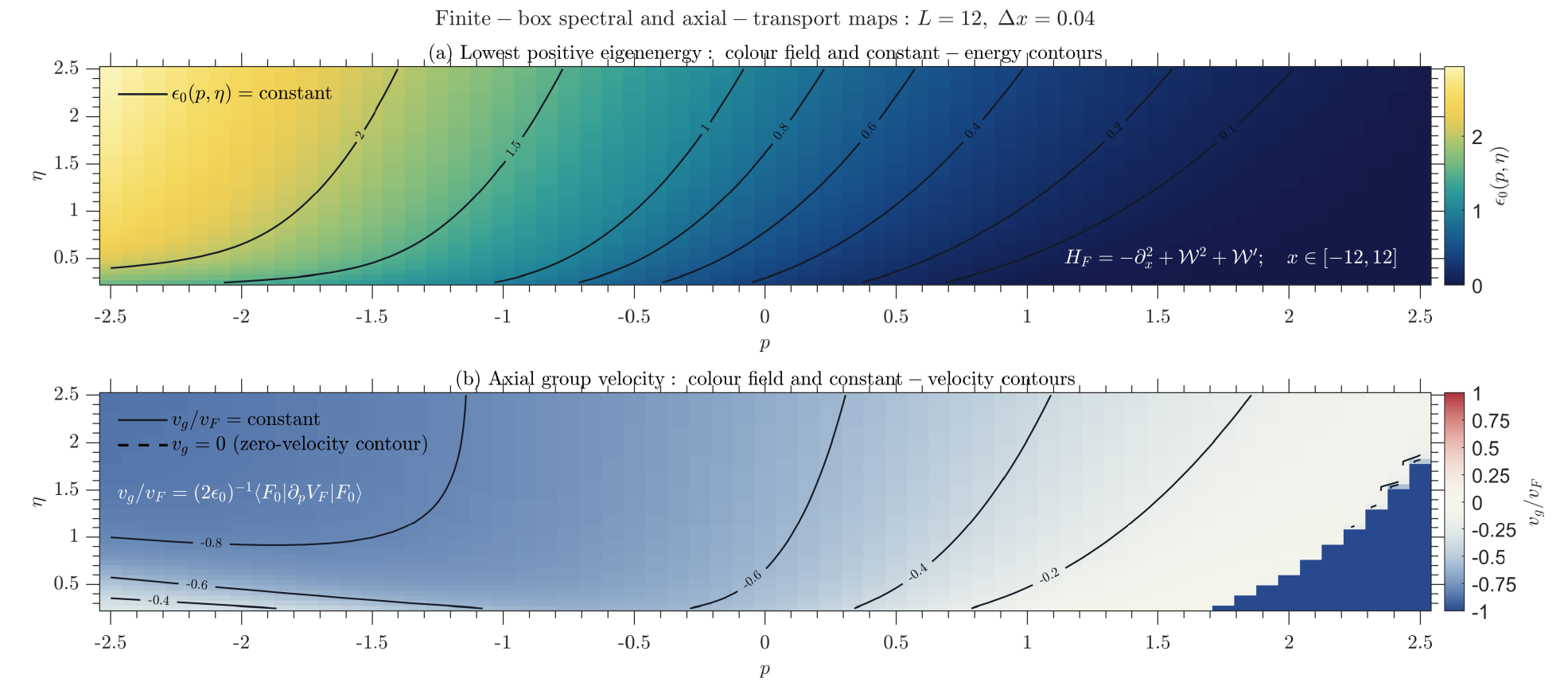}
 \caption{Finite-box maps of the lowest positive energy and its axial group velocity. (a) The color field is the lowest positive eigenenergy $\epsilon_0(p,\eta)$; the solid black curves are its constant-energy contours, labelled by their contour values. (b) The color field is the normalized axial group velocity $v_g/v_F$ of the same lowest eigenstate; solid black curves are nonzero constant-velocity contours and the dashed black curve is the zero-velocity contour. The velocity color scale is symmetric and fixed to the exact physical interval $[-1,1]$, following Eq.~\eqref{eq:velocity}. Any computed value outside this interval triggers a numerical warning; such values would saturate at the displayed color limits and must not be interpreted as physical. Both panels use $p\in[-2.5,2.5]$ on 61 points, $\eta\in[0.25,2.5]$ on 43 points, and a centered finite-difference grid on $[-12,12]$ with $\Delta x=0.04$. These are diagnostic finite-box maps, not phase diagrams or exact continuum boundaries; the coarse grid and finite interval should be refined for quantitative extraction of contour locations.
 \label{fig:maps}
 }
\end{figure*}

\begin{figure*}[htb]
 \centering
 \includegraphics[width=\textwidth]{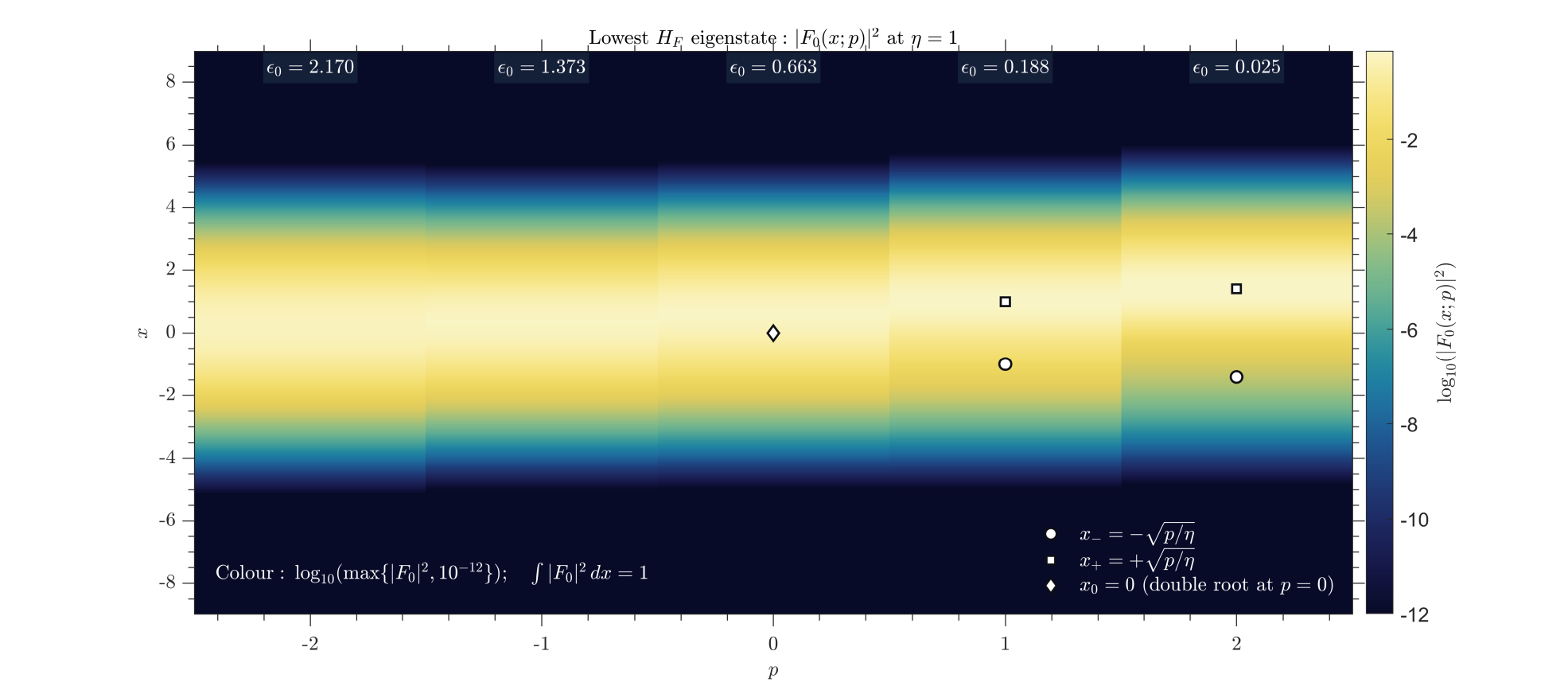}
 \caption{Momentum-resolved localization atlas of the lowest $H_F$ eigenstate at $\eta=1$. The background color represents $\log_{10}\{\max[|F_0(x;p)|^2,10^{-12}]\}$, where $F_0$ is normalized by $\int |F_0|^2\,\mathrm dx=1$; the floor $10^{-12}$ is used only for logarithmic display. The columns correspond to $p=-2,-1,0,1,2$, and the reported $\epsilon_0$ values identify the lowest eigenenergy of Eq.~\eqref{eq:partnerF} in each column. For $p>0$, open circles and open squares mark the negative and positive roots $x_\mp=\mp\sqrt{p/\eta}$ of the superpotential in Eq.~\eqref{eq:dimensionless}, respectively. At $p=0$, the open diamond marks the double root $x=0$; for $p<0$ there are no real roots and hence no root markers. These symbols identify zeros of the superpotential, not density maxima. The eigenproblem uses $[-9,9]$ and $\Delta x=0.025$.
 \label{fig:atlas}
 }
\end{figure*}

Differentiating Eq.~\eqref{eq:chirality} yields $v_g^{(n)}(p,\eta)=-v_g^{(n)}(-p,-\eta)$. Fig.~\ref{fig:transport}(a) shows the handedness relation between the dispersion branches, while Fig.~\ref{fig:transport}(b) shows the corresponding axial group velocities. For $\eta=1$, the lowest positive branch has $v_g/v_F\simeq-0.81002$ at $p=-2$, $-0.62351$ at $p=0$ and $-0.06004$ at $p=2$. Its nearly flat part carries little axial current even though it remains transversely localized. At $p=2$ the first excited branch has positive velocity of $0.21923v_F$, while the ground branch has negative velocity. Reversing the twist at fixed field reverses the corresponding propagation at opposite canonical momentum. The negative-energy partner has opposite group velocity at the same momentum. The two-parameter finite-box maps in Fig.~\ref{fig:maps} complement these one-dimensional cuts: panel (a) displays the lowest positive energy and its constant-energy contours, while panel (b) displays the group velocity of that same branch and its zero-velocity contour. Fig.~\ref{fig:atlas} provides a momentum-resolved view of the lowest-component density and marks the roots of the superpotential, allowing the motion of the localization regions to be compared directly with the actual eigenstate density. These statements describe the single-particle band structure. They do not establish quantized conductance, net equilibrium current, real-spin polarization, or immunity to backscattering; such claims would require occupations, contacts, valleys and disorder to be modeled.

\section{Graphene scales and continuum applicability}\label{sec:graphene}

The spectral problem has been solved in dimensionless form, but its connection to graphene requires restoring the material and geometric scales. We take $v_F=1.0\times10^6\,\mathrm{m\,s^{-1}}$ as a representative Fermi velocity and denote the graphene lattice constant by $a_{\rm gr}\simeq0.246\,\mathrm{nm}$ and the carbon--carbon bond length by $a_{\rm CC}\simeq0.142\,\mathrm{nm}$ \cite{castroNeto2009}. These microscopic lengths provide reference scales for assessing the continuum approximation; they are not parameters of the dimensionless Dirac operator.

For $w\ne0$, the dimensionless variables introduced in Eq.~\eqref{eq:dimensionless} give the characteristic geometric length and energy
\begin{equation}
 L_w=\frac{1}{|w|},\quad
 E_w=\hbar v_F|w|,
 \quad E=E_w\,\epsilon .
 \label{eq:graphenescales}
\end{equation}
When $|w|$ is expressed in $\mathrm{nm}^{-1}$,
\begin{equation}
 L_w=\frac{1}{|w|}\,\mathrm{nm},\quad
 E_w\simeq 0.6582\,|w[\mathrm{nm}^{-1}]|\,\mathrm{eV}.
 \label{eq:grapheneconversion}
\end{equation}
The corresponding axial pitch of the embedding in Eq.~\eqref{eq:embedding} is $2\pi/|w|$. For graphene electrons we take $|q|=e$. The magnetic parameter is related to the magnetic length by
\begin{equation}
 \ell_B=\sqrt{\frac{\hbar}{|q\B|}}
 \simeq\frac{25.66}{\sqrt{|\B[\mathrm T]|}}\,\mathrm{nm},
 \quad
 |\eta|=\frac{1}{2|w|^2\ell_B^2}.
 \label{eq:graphenemagnetic}
\end{equation}
Equivalently, for $|w|$ in $\mathrm{nm}^{-1}$,
\begin{equation}
 |\eta|\simeq
 \frac{|\B[\mathrm T]|}{1316.4\,|w[\mathrm{nm}^{-1}]|^2}.
 \label{eq:etabfield}
\end{equation}
The sign of $\eta=q\B\,\operatorname{sgn}(w)/(2\hbar|w|^2)$ depends on the charge, field orientation, and helicoid handedness. Numerical scale estimates below use its magnitude; the exact sign dependence is already encoded in Eq.~\eqref{eq:chirality}.

The strong-field scaling derived in Sec.~\ref{sec:scaling} introduces a second characteristic length,
\begin{equation}
 \ell_*=\frac{1}{|w|\,|\eta|^{1/3}}
 =\left(\frac{2\hbar}{|q\B w|}\right)^{1/3},
 \ 
 E_*=\frac{\hbar v_F}{\ell_*}=E_w|\eta|^{1/3}.
 \label{eq:graphenestar}
\end{equation}
Here $E_*$ is the energy unit of the quartic magnetic-reversal scaling problem, not an eigenenergy by itself. The asymptotic reduction requires $|\eta|\gg1$, or equivalently $|w|\ell_*\ll1$; using $\ell_*$ outside this regime is only a dimensional estimate, not a controlled strong-field approximation. In the separated-well regime, the two zeros of $\mathcal W$ occur at
\begin{equation}
 u_\pm=\pm\frac{1}{|w|}\sqrt{\frac{p}{\eta}},
 \qquad \frac{p}{\eta}>0.
 \label{eq:grapheneroots}
\end{equation}
For $p$ and $\eta$ both positive this can also be written as
$u_\pm=\pm\sqrt{2p}\,\ell_B$. The root separation is a geometric property of the superpotential; it should not be confused with the width of either eigenstate. In the local linearization around a root, the characteristic Gaussian envelope width is $1/(|w|\sqrt{s})$, where $s=2|\eta|b/\sqrt{1+b^2}$ and $b=\sqrt{p/\eta}$ for $p,\eta>0$. The local-envelope estimate is meaningful only when this width is small compared with the root separation and the superpotential is approximately linear across the packet, as required in Sec.~\ref{sec:regimes}. The nonzero local excitations in the separated-well limit also recover the graphene Dirac--Landau scale, that is, for $j=1,2,\ldots$,
\begin{equation}
 \begin{aligned}
E_j&=\hbar v_F|w|\sqrt{4|\eta|j}
 =v_F\sqrt{2\hbar|q\B|j}\\
 &\simeq36.3\sqrt{|\B[\mathrm T]|\,j}\,\mathrm{meV}.
\end{aligned}
 \label{eq:graphenelandau}
\end{equation}
This is the scale of the nonzero local excitations far from the magnetic-reversal region; it is not a statement that the full helicoidal problem possesses a normalizable $j=0$ Landau state. The full-line zero-mode analysis in Sec.~\ref{sec:magnetic} continues to apply.

As a representative conversion, take $|w|=0.01\,\mathrm{nm}^{-1}$, for which $L_w=100\,\mathrm{nm}$, the axial pitch is approximately $628\,\mathrm{nm}$, and $E_w\simeq6.58\,\mathrm{meV}$. The corresponding dimensionless magnetic couplings and strong-field scales are listed in Table~\ref{tab:graphenescales}. The field orientations are understood to be chosen so that the sign of $\eta$ is positive; reversing that sign reflects the dispersion according to Eq.~\eqref{eq:chirality} and does not change the scale estimates.
\begin{table}[!htbp]
 \centering
 \small
 \caption{Representative dimensional scales for a helicoidal graphene continuum model with $|w|=0.01\,\mathrm{nm}^{-1}$ and $v_F=10^6\,\mathrm{m\,s^{-1}}$. The values of $\ell_*$ and $E_*$ are the characteristic scales of the strong-field quartic reduction; that asymptotic description is more accurate when $|\eta|\gg1$.
 \label{tab:graphenescales}
 }
 \begin{ruledtabular}
\begin{tabular}{@{}rrrrr@{}}
 $|\B|$ (T) & $|\eta|$ & $\ell_B$ (nm) & $\ell_*$ (nm) & $E_*$ (meV)\\
 \midrule
 1 & 7.60 & 25.66 & 50.87 & 12.94\\
 10 & 75.96 & 8.11 & 23.61 & 27.88\\
 \end{tabular}
\end{ruledtabular}
\end{table}

For example, at $|\B|=10\,\mathrm T$ and $p=50$ with $p/\eta>0$, Eq.~\eqref{eq:grapheneroots} gives $|u_\pm|\simeq81.1\,\mathrm{nm}$, so the two roots are separated by approximately $162\,\mathrm{nm}$. The local linearization gives $s\simeq95.7$ and a characteristic envelope width of approximately $10.2\,\mathrm{nm}$ at either root. This estimate indicates a regime in which the local packets are spatially distinguishable at the level of the linearized model. It is not a substitute for computing the full eigenstate width and checking the actual density, particularly at finite momentum.

The relevant lattice-scale checks are
\begin{equation}
 |w|a_{\rm gr}\ll1,\qquad
 \ell_B\gg a_{\rm gr},\qquad
 \ell_*\gg a_{\rm gr},
 \label{eq:continuumchecks}
\end{equation}
together with the requirement that the actual transverse localization widths and all spatial variations retained in the continuum Hamiltonian remain smooth on the lattice scale. For the representative choice above, $|w|a_{\rm gr}\simeq2.46\times10^{-3}$; at $10\,\mathrm T$, $\ell_B/a_{\rm gr}\simeq33$ and $\ell_*/a_{\rm gr}\simeq96$. These comparisons show a separation between the nominal geometric, magnetic-gradient, and lattice lengths. They are necessary scale checks, not a proof that a mechanically realized graphene helicoid is described quantitatively by the intrinsic curved-surface Dirac operator.

This distinction is important. The Hamiltonian in Eq.~\eqref{eq:ham} is a well-defined continuum model on a prescribed smooth surface. It is not derived here from a relaxed honeycomb lattice with position-dependent hopping amplitudes. For elastically deformed graphene, lattice deformation can generate additional gauge and frame corrections beyond a simple geometric minimal coupling \cite{deJuan2013}. Generic spatially varying hoppings also need not justify a curved-space Dirac truncation by themselves \cite{roberts2022}. Accordingly, our scale estimates establish when the continuum model is separated from the atomic length scale, but do not establish microscopic realizability or quantitative agreement with a particular helicoidal graphene sample. That stronger claim requires a geometry-specific tight-binding derivation or numerical comparison, including the deformation-dependent hoppings, both valleys, and the relevant edge structure. The present results should therefore be interpreted as continuum predictions for a prescribed helicoidal surface, with graphene providing the material scale and a possible microscopic platform to be tested.

\section{Finite-width ribbons and boundary conditions}\label{sec:finite}

For a real nanoribbon the transverse domain is $-u_0\leq u\leq u_0$, and the infinite-line conclusions cannot be transferred indiscriminately to a finite interval. In the dimensionless representation let $d=|w|u_0$. Self-adjoint boundary conditions must annul the boundary form of $h$, proportional to $[\varphi_1^\dagger\sigma^1\varphi_2]_{-d}^{d}$. For example, a local reflecting boundary can be specified by $g(\pm d)=i s_\pm f(\pm d)$ with real $s_\pm$ (including the limiting case $f=0$). This enforces vanishing normal probability current at each edge. A choice $s_+=1$, $s_-=-1$ provides a representative infinite-mass-type condition in the adopted Pauli convention. Actual graphene edge conditions depend on atomic termination and can mix valleys \cite{akhmerov2008}. The dependence of nanoribbon properties on edge structure is also emphasized in the standard review of graphene electronic properties \cite{castroNeto2009}. Imposing Dirichlet conditions on both components at a physical edge overconstrains the first-order problem.

The finite-interval zero-mode problem can be stated exactly. At $\e=0$, Eq.~\eqref{eq:integral} gives
\begin{equation}
 f_0(x)=C_f e^{I(x)},\quad g_0(x)=C_g e^{-I(x)},
 \quad -d\leq x\leq d.
 \label{eq:finitezero}
\end{equation}
Both components are square-integrable on a finite interval. For the reflecting boundary family $g(\pm d)=is_\pm f(\pm d)$, a nontrivial mixed-component zero mode with $C_fC_g\ne0$ exists only if
\begin{equation}
 s_+e^{2I(d)}=s_-e^{2I(-d)},\quad
 \frac{C_g}{C_f}=is_+e^{2I(d)}.
 \label{eq:finitecompat}
\end{equation}
In particular, the boundary condition $g(-d)=g(d)=0$ admits the exactly normalized state
\begin{equation}
 \Psi_{0,+}(x)=
 \frac{e^{I(x)}}{\left[\int_{-d}^{d}e^{2I(y)}\,\dd y\right]^{1/2}}
 \begin{pmatrix}1\\0\end{pmatrix},
 \label{eq:finitezerof}
\end{equation}
whereas $f(-d)=f(d)=0$ admits the analogous lower-component state proportional to $e^{-I(x)}$. These are exact eigenstates of the corresponding finite-interval self-adjoint realizations, but their existence is imposed by the chosen edge conditions; it is not a bulk topological prediction. For the representative choice $s_+=1$, $s_-=-1$, Eq.~\eqref{eq:finitecompat} cannot be satisfied by a mixed-component state. Physical graphene edges generally require a microscopic valley/sublattice boundary model, so the component-selective examples above should be viewed as mathematically admissible boundary realizations rather than a universal prediction for a particular nanoribbon termination.

For nonzero energy, the example boundary conditions translate into $f'(\pm d)=[\W(\pm d)-s_\pm\e]f(\pm d)$ after eliminating $g$. They are energy dependent, so the scalar eigenproblem with such boundary conditions is not the same as the full-line supersymmetric problem. For $\e=0$ one must use the first-order equations directly. On a finite interval the two formal zero solutions in Eq.~\eqref{eq:integral} are integrable, but their existence as eigenstates is determined by the chosen boundary conditions. Consequently the absence of zero modes and equal component norms established on the full line are not universal finite-ribbon assertions. For modes whose probability is negligible near both boundaries, the full-line results provide a useful bulk approximation. A quantitative finite-width spectral analysis requires a specified edge model and is left for a separate study.

The conversion of the dimensionless results to graphene scales, together with the continuum-validity conditions and the limitations of a microscopic interpretation, is discussed in Sec.~\ref{sec:graphene}. In particular, the continuum model does not derive the helicoidal geometry from an atomistic elastic lattice and does not include strain-induced hopping corrections, real-spin effects, intervalley scattering, or edge reconstruction.

\section{Outlook: routes toward topological and finite-ribbon states}\label{sec:outlook}

The exact index result identifies what must change if genuinely protected zero modes are sought. Within a chiral-symmetric one-dimensional Dirac description, a nonzero domain-wall index requires opposite signs of the asymptotic effective off-diagonal coupling, rather than the equal-sign limits in Eq.~\eqref{eq:indexzero}. An engineered profile with $\W_{\rm eff}(-\infty)\,\W_{\rm eff}(+\infty)<0$ would therefore be a natural starting point for a Jackiw--Rebbi-type construction. As a simple exact model-level example, $\W_{\rm eff}(x)=\kappa x$ with $\kappa>0$ has index $+1$ in the convention of Eq.~\eqref{eq:chiralindex}, retains confining quadratic partner potentials, and supports the normalized chiral zero-mode spinor
\[
 \varphi_0(x)=\begin{pmatrix}0\\ (\kappa/\pi)^{1/4}e^{-\kappa x^2/2}\end{pmatrix},
 \quad H_G=-\partial_x^2+\kappa^2x^2-\kappa.
\]
This is not generated by the present axial-field projection and would require an additional engineered chiral-symmetric off-diagonal coupling. A conventional sublattice (Semenoff) mass proportional to the chiral grading matrix $\sigma^3$ would instead break the present chiral symmetry and cannot be substituted into this index argument without changing the symmetry analysis. One also cannot simply add a bounded offset to Eq.~\eqref{eq:dimensionless} and assume that its large-$|x|$ index changes.

A second direction is a finite-ribbon calculation using self-adjoint boundary conditions derived from a specified microscopic edge termination, including valley mixing where appropriate. Equations~\eqref{eq:finitezero}--\eqref{eq:finitezerof} show explicitly that finite-interval zero modes can depend on the edge domain even though the infinite-line operator has no zero mode. A systematic comparison between continuum boundary conditions and a helicoidal tight-binding model would determine which of these mathematical possibilities is physically realized.

A third direction is a controlled quasi-zero-mode splitting calculation. The local profiles around $x=\pm b$ provide a natural two-state basis. A matched-asymptotic construction or a Lyapunov--Schmidt/Schur-complement reduction can determine the leading splitting, its prefactor, and the range of $p/\eta$ in which the two-state description is accurate. The finite-plateau domain-wall analysis provides useful methodological guidance, but the growing tails and geometry-dependent slope in the present problem require a separate derivation \cite{lu2020domain}. Finally, a transport prediction for a contacted device would require occupations, valley and real-spin degrees of freedom, edge scattering, and disorder; the single-particle group velocities calculated here are a necessary band-structure input, not a conductance calculation.

\section{Conclusions}\label{sec:conclusion}

We have developed an exact and numerically tested description of massless Dirac quasiparticles on an infinite helicoid in a uniform magnetic field directed along its axis. The geometry converts the ambient field into the sign-reversing normal component in Eq.~\eqref{eq:normal}. After the unitary measure transformation, the covariant Hamiltonian in Eq.~\eqref{eq:ham} becomes the one-dimensional Dirac operator in Eq.~\eqref{eq:dimensionless}, with the effective superpotential given explicitly by the magnetic gauge shift divided by the helicoidal metric factor. This reduction isolates two inseparable geometric effects: the projected magnetic coupling and the metric renormalization of the longitudinal kinetic momentum.

The factorization in Eqs.~\eqref{eq:partnerF} and \eqref{eq:partnerG} establishes nonnegativity and exact supersymmetric isospectrality of the two component operators at every nonzero energy. Because their potentials are related by reflection, $V_G(x)=V_F(-x)$, the spinor components have equal integrated norms while their spatial profiles are mirror images. Thus, the distinct wells visible in Fig.~\ref{fig:potentials} represent pseudospin-resolved localization within one Dirac eigenstate, not two independently split spectra. The chiral symmetry gives the electron--hole pairing, while Eq.~\eqref{eq:chirality} gives the exact relation between opposite signs of the field--helicity coupling and opposite canonical momenta.

The global spectral conclusion follows from the asymptotics in Eq.~\eqref{eq:asymptotic}: for every fixed finite $p$ and every $\eta\ne0$, both partner potentials grow quadratically at both transverse ends. The transverse operator therefore has compact resolvent and a discrete spectrum, although the full surface remains noncompact along its axis and the discrete transverse levels form dispersive one-dimensional bands. The exact zero-energy solutions in Eq.~\eqref{eq:integral} fail the full-line $L^2$ condition. In addition, the chiral index in Eqs.~\eqref{eq:chiralindex} and \eqref{eq:indexzero} vanishes because the effective superpotential has the same asymptotic sign at both ends. The index result rules out a net unpaired chiral zero mode; the direct normalizability argument is stronger and proves that neither chiral kernel contains a zero mode for this full-line model.

The low-energy regime nevertheless has a clear domain-wall interpretation, shown in Fig.~\ref{fig:domainwall}. When $p/\eta>0$, the two zeros of $\W$ generate a kink-like and an antikink-like localization region with opposite local chiral character. Their approximate envelopes are separated in space and their overlap is suppressed by the action in Eq.~\eqref{eq:action}. The variational construction in Sec.~\ref{sec:regimes} establishes that the lowest positive energy tends to zero as $p\to+\infty$ at fixed $\eta>0$, while remaining strictly positive for every finite $p$. This is a quasi-zero-mode limit, not an exact zero mode and not a topologically protected state. We deliberately do not infer a complete tunnelling formula from the barrier action alone; determining the leading splitting and prefactor is a distinct asymptotic problem.

The analytical approximations have complementary and restricted domains. The near-axis oscillator expression in Eq.~\eqref{eq:local} is useful only when its wavefunction remains within the small-$|x|$ expansion region; it is not a global quantization rule. The strong-field rescaling leading to the quartic partner problem in Eq.~\eqref{eq:quartic} captures a different regime associated with the magnetic-reversal region. Its numerical convergence is displayed in Fig.~\ref{fig:scaling}, where both of the lowest scaled branches approach the corresponding quartic eigenvalues. The convergence data in Table~\ref{tab:convergence} and the comparisons in Fig.~\ref{fig:approx} quantify the limitations of the local oscillator approximation and support the numerical treatment of the full operator.

The spatial and dynamical consequences are summarized by Figures~\ref{fig:densities}, \ref{fig:dispersion}, and \ref{fig:transport}; the complementary two-parameter maps and momentum-resolved localization atlas are given in Figures~\ref{fig:maps} and \ref{fig:atlas}. The component densities are displaced in opposite transverse directions while their integrated weights remain equal. The dispersion is generally asymmetric in canonical momentum at fixed signed $\eta$, and the handedness relation reflects the branches under $p\mapsto-p$. The Hellmann--Feynman formula in Eqs.~\eqref{eq:velocity} and \eqref{eq:scalar_velocity} connects the band slope to the expectation value of the projected axial velocity and yields the exact bound $|v_g|\leq v_F$. In particular, a nearly flat low-energy segment corresponds to a strongly reduced axial group velocity, even though the state remains transversely confined. This is a single-particle propagation effect; quantized conductance, equilibrium current, spin polarization, or immunity to backscattering do not follow without a device-level treatment of occupations, contacts, valleys, and disorder.

The graphene conversion in Sec.~\ref{sec:graphene} assigns the characteristic energy $\hbar v_F|w|$ and length $|w|^{-1}$ to the dimensionless spectrum, relates $\eta$ to the magnetic length, and identifies the additional magnetic-gradient scale of the quartic limit. The nonzero local excitations in the separated-well regime recover the corresponding graphene Dirac--Landau energy scale in Eq.~\eqref{eq:graphenelandau}. The representative values in Table~\ref{tab:graphenescales} show that the geometric, magnetic, and magnetic-gradient lengths can lie well above the graphene lattice constant for representative twist densities and fields. The root positions and local-envelope estimates further indicate how the momentum-dependent localization can be expressed in nanometres. These comparisons establish scale separation within the prescribed continuum model; they do not constitute a microscopic derivation of that model from a strained honeycomb lattice. Quantitative predictions for a fabricated helicoidal graphene sheet require a geometry-specific tight-binding validation that includes deformation-dependent hopping, valley structure, and boundary conditions.

Finally, the distinction between the infinite helicoid and a finite ribbon is essential. On a finite interval, both formal zero-energy profiles are integrable, and Eqs.~\eqref{eq:finitezero}--\eqref{eq:finitezerof} exhibit exact zero modes for particular self-adjoint boundary realizations. Their existence is boundary-condition dependent and cannot be promoted to a universal prediction for graphene edges without a microscopic edge model. The most direct next steps are therefore (i) a matched-asymptotic or Schur-complement derivation of the quasi-zero-mode splitting, (ii) a finite-width continuum calculation matched to valley-aware tight-binding boundary conditions, and (iii) a deliberately engineered chiral-symmetric off-diagonal coupling profile with opposite asymptotic signs if a nonzero index and genuinely protected domain-wall state are desired. These extensions build on the present exact spectral framework while keeping bulk topology, boundary physics, and single-particle transport conceptually distinct.

\begin{acknowledgments}
This research was supported by the Department of Education of the Junta de Castilla y Leon and FEDER Funds (Reference: CLU-2023-1-05) and also by the project PID2023-148409NB-I00, funded by MICIU/AEI/10.13039/501100011033 .
\end{acknowledgments}

\section*{Code and Data availability}
No external data or code were used, and no new dataset or code was generated. All numerical results can be reproduced using the model and computational procedures specified in Secs.~\ref{sec:numerics} and \ref{sec:graphene}, together with Tables~\ref{tab:convergence}, \ref{tab:figureparameters}, and \ref{tab:graphenescales}.

\section*{Author contributions}
All authors contributed equally to the conceptualization, methodology, formal analysis, investigation, validation, and writing of the original draft and its review. All authors read and approved the final version of the manuscript.

\section*{Declaration of conflict of interest}
The authors declare that they have no conflict of interest.

\end{document}